\documentclass[12pt,hidelinks]{article}
\usepackage[body={17.5cm, 22cm},right=2cm]{geometry}
\usepackage[utf8]{inputenc}
\usepackage{color}
\usepackage{amssymb,graphicx}
\usepackage{amsmath}
\usepackage{epsfig}
\usepackage{lmodern}
\usepackage[normalem]{ulem}
\usepackage{bm}
\usepackage{comment}
\usepackage[bookmarks=true,pdfborder={0 0 0}]{hyperref}
\usepackage[
    natbib=true,
    style=numeric-comp,
    sorting=none
]{biblatex}
\usepackage{booktabs}
\usepackage{siunitx}
\usepackage{dutchcal}

\usepackage{orcidlink}
\usepackage{graphicx}
\usepackage{subcaption}
\usepackage{float}
\allowdisplaybreaks

\DeclareUnicodeCharacter{223C}{\ensuremath{\sim}}
\DeclareUnicodeCharacter{2212}{\ensuremath{-}}
\DeclareUnicodeCharacter{2243}{\ensuremath{\simeq}}
\DeclareUnicodeCharacter{2248}{\ensuremath{\approx}}\DeclareUnicodeCharacter{00B1}{\ensuremath{\pm}}
\DeclareUnicodeCharacter{2013}{--}
\DeclareUnicodeCharacter{2014}{---}
\DeclareUnicodeCharacter{0308}{\"{}}

\definecolor{myorange}{RGB}{199,146,32}
\definecolor{myblue}{RGB}{35,20,180}
\definecolor{myviolet}{RGB}{127, 0, 255}

\begin{document}
\setcounter{page}{0}
\thispagestyle{empty}

\parskip 3pt

\font\mini=cmr10 at 2pt

\begin{titlepage}
\noindent \makebox[14.5cm][l]{\footnotesize \hspace*{-.2cm} }{\footnotesize
DESY-26-126}  \\  [-1mm]
~\vspace{1cm}
\begin{center}

{\LARGE \bf  Transient Cosmic Strings }
\\ \vspace{1.6mm}

\vspace{0.8cm}

		{\large
        Marco Gorghetto\,\orcidlink{0000-0002-5479-485X},$^{a,b,c}$\,
          Riccardo Natale\,\orcidlink{0009-0000-7058-6981},$^{c}$\, and Géraldine Servant\,\orcidlink{0000-0002-3063-363X}$^{c,d}$
          }

		\vspace{.8cm}

		{\normalsize { \sl $^{a}$
				Dipartimento di Fisica, Università di Trieste, Strada Costiera 11, I-34151 Trieste, Italy
                }}

            \vspace{.3cm}

		{\normalsize { \sl $^{b}$
				INFN, Sezione di Trieste, Via Valerio 2, 34127 Trieste, Italy
                }}

            \vspace{.3cm}

        {\normalsize { \sl $^{c}$
				Deutsches Elektronen-Synchrotron DESY, Notkestr. 85, 22607 Hamburg, Germany

                }}

            \vspace{.3cm}
		{\normalsize { \sl $^{d}$          II. Institute of Theoretical Physics, Universitat Hamburg, 22761, Hamburg, Germany
				}}

\end{center}

\vspace{1.0cm}
\begin{abstract}
\vspace{0.2mm}

Long-lived cosmic strings from a global $U(1)$ symmetry, such as the Peccei--Quinn (PQ) symmetry, are expected if the symmetry breaks after inflation. We study instead a PQ field that starts with an almost homogeneous radial displacement much larger than its vacuum expectation value, as can result from inflationary fluctuations or from a coupling to the inflaton or to curvature. When the field oscillates in its quartic potential, parametric resonance amplifies its fluctuations until it is fully fragmented. Combining analytic estimates with 3D lattice simulations, we show that string loops are then produced in periodic bursts, each time the average field crosses the origin. Once the oscillations end, the field settles on one side of the vacuum manifold, so that the resulting \emph{transient} string network is biased and decays shortly afterwards; only for a small set of initial displacements is the network weakly biased and long-lived. Our results therefore do not support the expectation that parametric resonance leads to symmetry restoration and to a long-lived string network. We also compute the spectrum and abundance of the axions produced. Observational implications for axion dark matter, domain walls and gravitational waves are discussed in companion papers.

\vspace{2mm}

\end{abstract}
\vspace{2cm}

\end{titlepage}

\newpage

\newpage
{\fontsize{11}{10.8}
\tableofcontents
}

\section{Introduction}

Cosmic strings are fascinating ultra-energetic topological defects that form when a $U(1)$ symmetry is spontaneously broken in the early Universe~\cite{Vilenkin:2000jqa}, and offer a rare macroscopic manifestation of fundamental new physics to be tested observationally~\cite{Auclair:2019wcv,Gouttenoire:2019kij}. Most of the literature concerns long-lived networks of long strings. Here we point out that short-lived strings may have been present temporarily in the early Universe, still leaving an imprint on the Universe we observe today.

Our analysis applies to any complex scalar field with a spontaneously broken
global $U(1)$ symmetry, but it is particularly relevant for the Peccei--Quinn
(PQ) field, whose phase, the axion, solves the strong CP
problem~\cite{Peccei:1977hh,Weinberg:1977ma,Wilczek:1977pj} and can make up
the dark matter~\cite{Abbott:1982af,Dine:1982ah,Preskill:1982cy}. Axion
cosmology is commonly divided into two scenarios, depending on whether the PQ
symmetry is broken before or during inflation, or after
it~\cite{Marsh:2015xka}. Axion strings, their contribution to the axion
abundance~\cite{Gorghetto:2024vnp,Gorghetto:2018myk,Fleury:2015aca} and their
gravitational-wave
signals~\cite{Auclair:2019wcv,Gouttenoire:2019kij,Gorghetto:2021fsn} are
expected only in the post-inflationary scenario; in the pre-inflationary one,
any defect is diluted away.

In this paper we study a class of pre-inflationary scenarios in which this
expectation fails. We consider a PQ field that, at the end of inflation, is
displaced almost homogeneously to a radial value $\phi_i\gg f_a$, where $f_a$ is its vacuum expectation value, instead of sitting at the origin or at the minimum of its potential as usually assumed. Such a displacement arises naturally if the potential is flat, from inflationary fluctuations or from a coupling of the field to the inflaton or to curvature. While large initial field values have been studied extensively for rotating axions,\footnote{Rotating axions lead to kinetic
misalignment~\cite{Chang:2019tvx,Co:2019jts,Co:2019wyp,Co:2020jtv,Co:2020xlh,Co:2020dya,Eroncel:2022vjg,Eroncel:2024rpe,Morgante:2025lav,Eroncel:2025qlk,Bodas:2025eca} and to a period of
kination~\cite{Gouttenoire:2021wzu,Gouttenoire:2021jhk,Co:2021lkc}. A
rotation, however, requires terms that break the $U(1)$ symmetry explicitly.} our starting point is instead the minimal PQ Lagrangian with a quartic Mexican-hat potential, and only the initial field value is modified.

With this initial condition the field oscillates radially, and parametric
resonance amplifies its fluctuations until it is completely fragmented. The
resonance of a complex field, and the possible formation of strings, were
first studied in the context of preheating~\cite{Tkachev:1995md,Kasuya:1997ha,Tkachev:1998dc,Kasuya:1999hy},
and later for the PQ field after inflation~\cite{Kawasaki:2013iha}, including
the case in which it is the inflaton~\cite{DalCin:2023uai}. Depending on the
parameters, these works found that strings form. This was interpreted as a
non-thermal restoration of the symmetry: the fluctuations amplified by parametric resonance modify the effective potential so that it develops a minimum at the origin, and once they
redshift the symmetry breaks again and defects form, in a non-thermal phase transition. A long-lived string network is then
commonly assumed to follow.

Our 3D simulations, performed in radiation domination
for $\phi_i/f_a\lesssim500$, do not support this picture. We find that
string loops are produced while the field is still oscillating, in bursts,
each time the spatial average of the PQ field crosses the origin. The mechanism is analogous to Schwinger pair production, as pointed out in Ref.~\cite{Fedderke:2025sic}
for a rotating field, and is not of the Kibble type. When the oscillations
end, the field settles on one side of the vacuum manifold, selected by
$\phi_i$, just as it would without fragmentation. The phase is therefore not
uniformly distributed around the $U(1)$ circle: the string network is biased,
and it decays shortly afterwards. Only for a small set of values of
$\phi_i/f_a$, for which the last oscillation ends close to the origin, is the
bias small and the network longer-lived than our simulations. In this sense,
parametric resonance does not change the outcome of the homogeneous evolution,
and in particular does not by itself produce a long-lived string network.
Long-lived strings can still form through the overshoot
mechanism~\cite{Lyth:1992tw,Gorghetto:2023vqu}, if the initial displacement
varies by more than $f_a$ over super-horizon scales, but this is unrelated to
the resonance and depends on the origin of the displacement.

Parametric resonance of the PQ field produces axions that may account for the dark matter, as suggested in Refs.~\cite{Co:2017mop,Co:2020dya} without a study of the nonlinear dynamics. Thus, we also compute the spectrum and the number density of the axions produced during the whole process. The nonlinear dynamics imprints three peaks on the spectrum, at momenta of the order of the resonant one. In addition, as the field settles into the minimum, nonlinear effects transfer part of the energy from the IR to the UV. As a result, the axion number density is somewhat below the analytic estimate used in earlier works. These results are the input for a reassessment of axion dark matter
from parametric resonance, which we present in a companion
paper~\cite{GNS2026DM}; applications to transient domain walls and to gravitational waves from transient strings are discussed in Refs.~\cite{GNS2026DW,GNS2026GW}.

The paper is organized as follows. In Section~\ref{sec:radial-oscillations} we study the linearized (Mathieu) equations of motion of the field and derive analytically the instability bands and the associated growth rates. We also show that, already in the linear regime, the field separates into domains in which the phase has opposite sign; the surfaces between these domains later act as seeds for the string loops, as first pointed out in Ref.~\cite{Fedderke:2025sic}. In Section~\ref{sec:nonlinear} we study the nonlinear evolution on the lattice: strings form each time the oscillating field crosses the origin, and the resulting network is generically biased and decays soon afterwards. In Section~\ref{sec:numberdensity} we compute the spectrum and the total number density of the axions once the field has settled into one of the minima, $\phi_0=\pm f_a$. We summarize in Section~\ref{sec:summary}; further analytical details are given in Appendix~\ref{app:Mathieu}.

\section{Radial oscillations and parametric resonance}\label{sec:radial-oscillations}

We consider a complex scalar field $\Phi$ with  Lagrangian
\begin{equation}\label{eq:pot}
    \mathcal{L} = |\partial_\mu \Phi|^2- V \, , \quad \ V=\lambda \left(|\Phi|^2-\frac{f_a^2} {2}\right)^2 \, , \quad \Phi=\frac{r}{\sqrt{2}} e^{i\theta}=\frac{\phi+i\chi}{\sqrt{2}} \, ,
\end{equation}
with a $U(1)$ Peccei--Quinn (PQ) symmetry spontaneously broken at $\Phi =f_a/\sqrt{2}$. The axion $\theta(x)$ is the phase of $\Phi(x)$, while $r\equiv\sqrt{2}|\Phi|$ is a heavier radial mode with mass $m_r^2=2\lambda f_a^2$. $\theta$ can be either the QCD axion or an axion-like particle (ALP), with a potential $V_a$ to be added to Eq.\,\eqref{eq:pot}.

We assume that in the early Universe, e.g. during inflation, the radial mode acquires an approximately homogeneous value $r=\phi_i \gg f_a$.
Such a large field displacement arises automatically from inflationary fluctuations~\cite{Starobinsky:1986fx, Finelli:2008zg, Woodard:2025cez}: provided $\lambda \ll 1$, during inflation the field reaches an equilibrium distribution with typical value $\phi_i \simeq 0.4\, H_{\rm inf}/\lambda^{1/4}$, where $H_{\rm inf}$ is the inflationary Hubble scale~\cite{Starobinsky:1994bd}. The large displacement could also arise from a non-minimal coupling of $\Phi$ to the Ricci scalar or to the inflaton; see our companion paper \cite{GNS2026DM}.
In the first case, inflation generates perturbations in both $r$ and $\theta$, while in the second case mostly in $\theta$. As we will discuss in \cite{GNS2026DM}, these can be small enough to avoid observable dark matter isocurvature fluctuations at CMB scales. For the effects of parametric resonance, the exact form of the initial fluctuations is unimportant, provided that $\langle\delta r^2\rangle\ll f_a^2$ and $\langle\delta\theta^2\rangle\ll1$ within a causally connected patch, where $\langle\cdot\rangle$ denotes the spatial average and $\delta A\equiv A-\langle A\rangle$ the fluctuation of a quantity $A$.

\vspace{2mm}\noindent
{\bf Zero mode evolution.}\nopagebreak
\vspace{-1mm}

\noindent
Initially, the field follows the homogeneous equations of motion (EoM) from Eq.~\eqref{eq:pot}. We work with the real and imaginary components $\phi$ and $\chi$, initially decoupled from each other. Since the axion potential $V_a$ is negligible, we set $\chi=0$ without loss of generality;
$\phi$  obeys
\begin{equation}\label{eq:EoM-phi}
\ddot{\phi}+3H\dot{\phi}+V'(\phi)=0 \, ,
\end{equation}
with $H=\dot a/a$. Hubble friction keeps $\phi$ frozen at $\phi_i$ until $H$ drops below the effective mass $\sqrt{V'(\phi_i)/\phi_i}=\sqrt{\lambda}\,\phi_i$, at which point $\phi$ begins oscillating homogeneously about $\phi=0$ several times. We denote by $a_i$ the scale factor at this time, i.e. $H(a_i)=\sqrt{\lambda}\,\phi_i$. If $\lambda \ll 1$, as required for the axions produced by parametric resonance to constitute the dark matter~\cite{Co:2017mop,GNS2026DM}, the oscillations begin during radiation domination, when $H = 1/(2t)$ and $a \propto \sqrt{t}$; we assume this from now on. We do not expect our main results to change qualitatively if the oscillations instead begin during the short period of matter domination following inflation.

\begin{figure}
    \centering
    \includegraphics[width=0.45\linewidth]{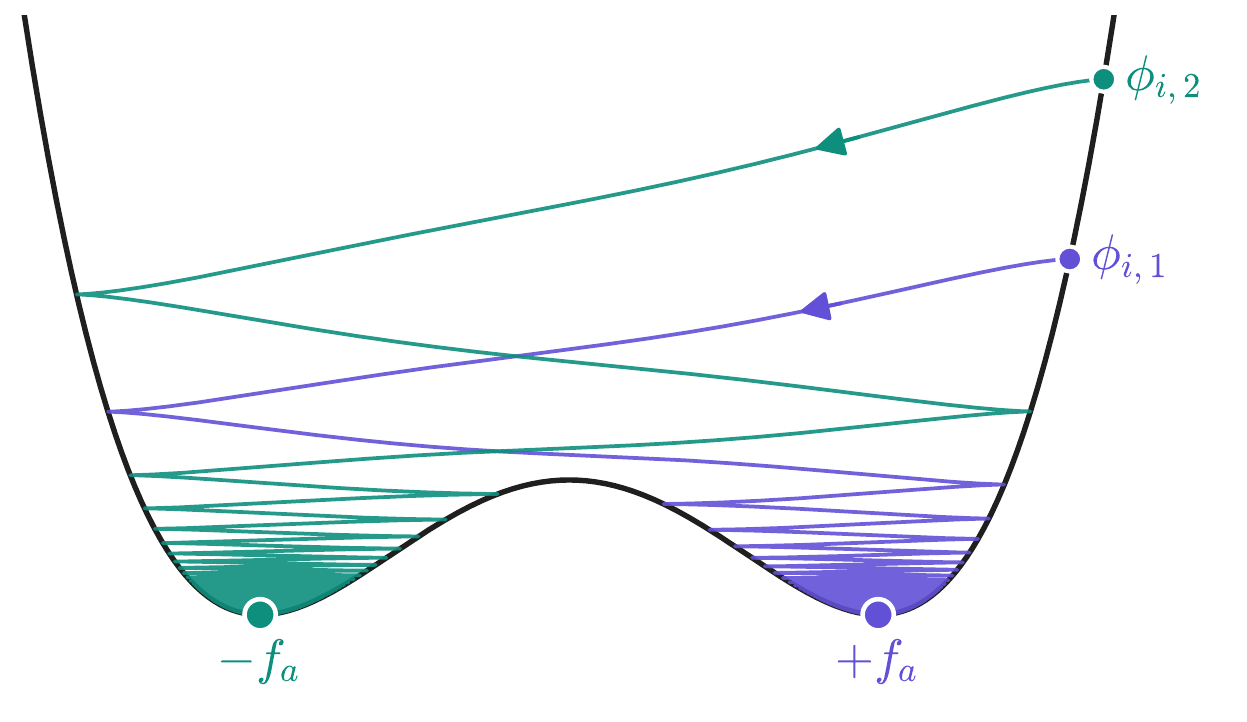}
     \  \ \ \ \includegraphics[width=0.45\linewidth]{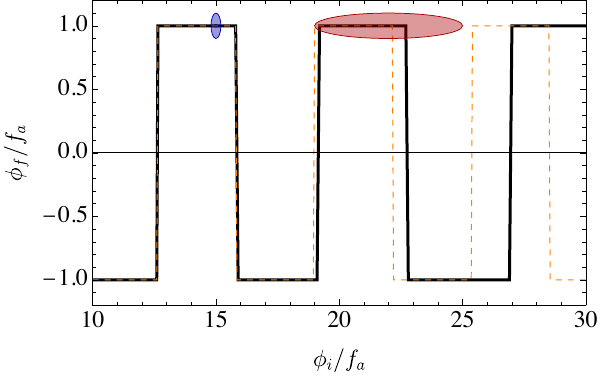}
    \caption{{\small {\bf\emph{Left:}}  Oscillation amplitude of the radial mode $\phi$ of the PQ field, starting from an almost homogeneous initial value $\phi_i\gg f_a$. Different displacements (green, purple) may lead to different selections of the vacuum.    {\bf\emph{Right:}} Final value $\phi_f$ of the zero mode of $\phi$ once the oscillations have ended, as a function of  $\phi_i$. The dashed orange line is for the homogeneous case, where no parametric resonance occurs; the black line includes parametric resonance.    The red and blue ovals indicate a large or small spatial spread of the initial displacement $\phi_i$ over comoving distances larger than $H_{\rm min}^{-1}$, the Hubble length when $\phi$ reaches the minimum. The spread depends on the mechanism that sets the initial displacement of the radial mode (e.g., by inflationary fluctuations, or a nonminimal coupling to the curvature, respectively).}
    }
    \label{fig:oscillations}
\end{figure}

Initially, the quartic term in $V$ dominates over most of the oscillation, and the system settles into a stationary state in which the oscillation amplitude decreases as $\phi\propto a^{-1}$. The oscillation frequency is of the order of the effective mass and
depends on the amplitude as $\omega\sim
\sqrt{\lambda}\,\phi\propto a^{-1}$, and likewise decreases with time. These facts can be seen by rewriting Eq.\,\eqref{eq:EoM-phi} in terms of $\varphi\equiv a\phi/\phi_i$ and conformal time $\tau\equiv\int^t_0 dt'/a(t')=\sqrt{\tau_i/H}$, with $\tau_i= 1/(\sqrt{\lambda}\phi_i)$,
\begin{equation}\label{eq:EoM-varphi}
    \varphi'' + \lambda\phi_i^2\varphi\left(\varphi^2-a^2 f_a^2/\phi_i^2\right) =0  \, ,
\end{equation}
where $\varphi'\equiv d\varphi/d\tau$, and we used that $a''/a=0$ in radiation domination. For $\phi_i\gg f_a$ the last term  is negligible, so Eq.\,\eqref{eq:EoM-varphi} becomes $\varphi''+\lambda \phi_i^2\varphi^3=0$, which has the approximate solution
\begin{equation}\label{eq:phibar}
   \bar{\phi}(\tau)\simeq  \phi_i\frac{a_i}{a(\tau)}\cos\left[c\sqrt{\lambda}\phi_i(\tau-\tau_i)\right]\, ,
\end{equation}
with $c\simeq 0.8472$. This stationary regime is valid until the amplitude of $\phi$ becomes of order $f_a$. Since $\phi\propto a^{-1}$, this happens approximately when $a=a_{\rm min}$ and $H=H_{\rm min}$ given by
\begin{equation}\label{eq:aminoai}
    \frac{a_{\rm min}}{a_i}=\left(\frac{\sqrt{\lambda}\phi_i}{H_{\rm min}}\right)^\frac12\simeq\frac{\phi_i}{f_a} \, .
\end{equation}
At that point (i.e. in approximately $\log(\phi_i/f_a)$ e-folds), $\phi$ settles into one of the two minima, $\phi=\pm f_a$, with
the outcome determined by $\phi_i$. Fig.~\ref{fig:oscillations} (left) sketches the evolution of the amplitude of the oscillations for two displacements. Initial values leading to the same minimum form bands of width of order a few $f_a$, see dashed orange lines in Fig.~\ref{fig:oscillations} (right), which are separated by a discrete number of displacement values where the field lands exactly at the top, $\phi=0$.

\vspace{2mm}\noindent
{\bf Parametric resonance.}\nopagebreak

\vspace{-1mm}
\noindent
Fluctuations of both the real and imaginary components grow exponentially in this system and, after a brief initial
period, modify the homogeneous evolution described above. We track this
growth perturbatively in terms of the normalized fields
$\varphi\equiv a \phi/\phi_i$, $\mathcal{X}\equiv a \chi/\phi_i$
decomposed as
$\varphi=\varphi_0+\delta\varphi$ and
$\mathcal{X}=\mathcal{X}_0+\delta\mathcal{X}$, where
$\varphi_0=\langle\varphi\rangle$ and $\mathcal{X}_0=\langle\mathcal{X}\rangle$ are the zero modes. For $|\delta\varphi|,|\delta\mathcal{X}|\ll\varphi_0$,
the EoM following from  Eq.\,\eqref{eq:pot},
linearized in the fluctuations, read
\begin{equation}\label{eq:M0}
      \bigl( \partial_\tau^{2} - \nabla^{2} + 3\lambda\phi_i^2\varphi_0^{2} \bigr)\, \delta\varphi = 0  \, , \ \qquad       \bigl( \partial_\tau^{2} - \nabla^{2} + \lambda\phi_i^2\varphi_0^{2} \bigr)\, \delta\mathcal{X} = 0 \, .
\end{equation}
\begin{figure}
    \centering
    \includegraphics[width=0.45\linewidth]{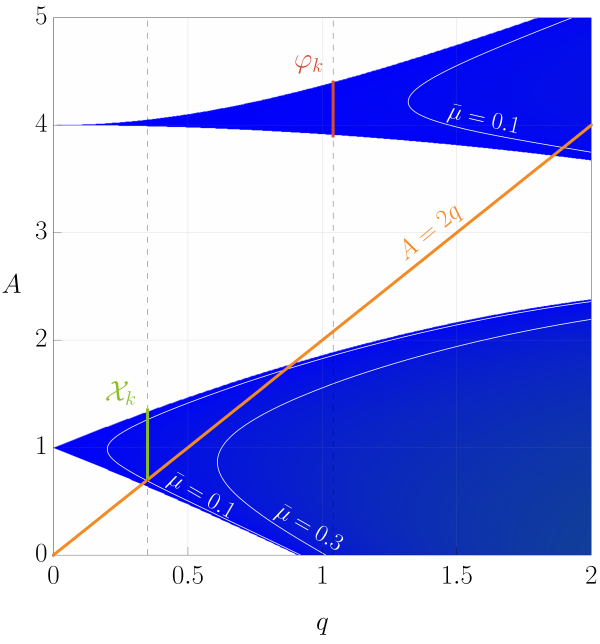}\ \
    \raisebox{0.8cm}{\includegraphics[width=0.45\linewidth]{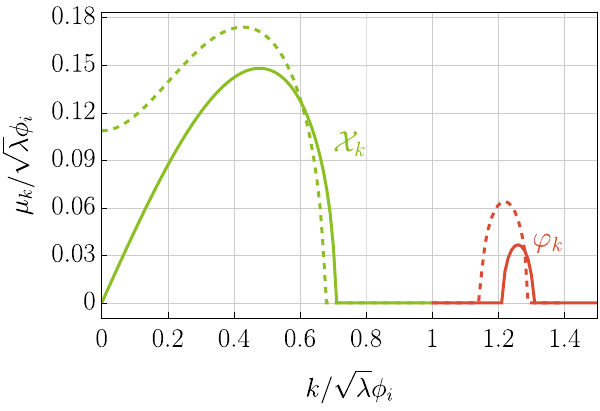}}
    \caption{
    {\small {\bf\emph{Left:}} Stability chart of the Mathieu equation, Eq.\,\eqref{eq:Mathieu}. The line $A=2q$ corresponds to zero-momentum fluctuations, $k=0$, so only the region above it, $A>2q$, which covers all nonzero momenta, is physically relevant (see Eqs.\,\eqref{M1} and \eqref{M2}). For the real and imaginary parts, $\varphi_k$ and $\mathcal{X}_k$, the parameter $q$ is fixed to $q_\varphi\simeq1.04$ and $q_\mathcal{X}\simeq0.35$, respectively. The corresponding (red and green) lines of constant $q$ cross the second and the first instability band, respectively.  {\bf\emph{Right:}} The resulting Floquet exponent for the real and imaginary parts as a function of the comoving momentum; for the latter, fluctuations of comoving momentum of order $0.5\sqrt{\lambda}\phi_i$ get resonantly enhanced at the rate $\mu_{k_\star}\sim 0.2 \sqrt{\lambda}\phi_i$. The solid line is computed from the exact solution of Eq.\,\eqref{eq:EoM-varphi}, while the dashed from the approximation of Eq. \eqref{eq:phibar}.}
    }
    \label{fig:Mathieu}
\end{figure}
Passing to Fourier space, $\varphi=\int\!\frac{d^3k}{(2\pi)^3}\, e^{-ikx}\,\varphi_k$, where $k$ is the comoving momentum, and using the rescaled time $z\equiv c\sqrt{\lambda}\phi_i\,(\tau-\tau_i)$, Eqs.\,\eqref{eq:M0} reduce to a pair of Mathieu equations:
\begin{align}
\label{M1}\frac{d^2\varphi_k}{dz^2}+&\left[A_{\varphi}+2q_\varphi\cos(2z)\right]\varphi_k=0, \, \, \,\, \qquad A_\varphi=\frac{k^2}{c^2\lambda\phi_i^2}+2q_\varphi \, , \quad q_\varphi =\frac{3}{4c^2}\simeq 1.04 \\
\label{M2}\frac{d^2\mathcal{X}_k}{dz^2}+&\left[A_\mathcal{X}+2q_\mathcal{X}\cos(2z)\right]\mathcal{X}_k=0\, \ \qquad A_\mathcal{X}=\frac{k^2}{c^2\lambda\phi_i^2}+2q_\mathcal{X} \, , \quad q_\mathcal{X} =\frac{1}{4c^2} \simeq0.35\,
\end{align}
where we used the approximation of $\varphi_0=a\bar\phi$ in Eq.\,\eqref{eq:phibar} and only kept the quartic term in the potential, which is valid when $\phi\gg f_a$.
The solution of Eqs.\,\eqref{M1} and\,\eqref{M2} for each mode takes the Floquet form $\varphi_{k}(z)\propto P_k(\tau)\,e^{\pm\mu_k \tau}$ with $P_k(\tau)$
periodic; a nonzero real part of $\mu_k$ signals exponential growth. Such
unstable momenta can be read off from the stability chart
of the Mathieu equation,
\begin{equation}\label{eq:Mathieu}
  d^2\varphi/dz^2 + \bigl[A + 2q\cos(2z)\bigr]\varphi = 0 \, ,
\end{equation}
shown for generic $(A,q)$ in Fig.\,\ref{fig:Mathieu} (left), where the blue
regions  have $\operatorname{Re}\bar{\mu}\neq0$ (defined by $\bar{\mu}\equiv\mu/(c\sqrt{\lambda}\phi_i)$ and $\varphi(z)\propto e^{\bar{\mu}z}$). Matching to
Eqs.\,\eqref{M1} and~\eqref{M2}, the resonance parameter $q$ is fixed to $q_\mathcal{X}\simeq0.35$ and $q_\varphi\simeq1.04$, while $A$ increases with $k$, starting from $A=2q$ at $k=0$ (orange line). Each unstable mode therefore traces a vertical line above $A=2q$: the
green line for the imaginary part, which crosses the first instability band, and the red line for the real part, which crosses the (weaker) second band.

Figure~\ref{fig:Mathieu} (right) shows the magnitude of $\mu_k$, computed from
the exact solution of Eq.\,\eqref{eq:EoM-varphi} (solid) and from
the approximation of Eq.\,\eqref{eq:phibar} (dashed). In the limit $q\ll1$, the first band peaks at $A=1+O(q^{2})$ with $\bar{\mu}\simeq q/2$, giving at the peak $\mu_{k_\star}\simeq\sqrt{\lambda}\phi_i/(8c)\simeq0.15\,\sqrt{\lambda}\phi_i$ with
$k_\star=(c^{2}-1/2)^{1/2}\sqrt{\lambda}\phi_i\simeq0.47\,\sqrt{\lambda}\phi_i$, in
agreement with Fig.~\ref{fig:Mathieu}. Thus, the resonant band  sits at comoving momenta of order the effective mass $\sqrt{\lambda}\phi_i$. Both instability bands are fixed in comoving $k$ because the quartic potential is conformally invariant: expansion does not drag modes across them, and the resonance proceeds as in flat space.

Consequently, small initial fluctuations of $\varphi$ and $\mathcal{X}$ at momenta $k_\star$ get exponentially enhanced over a time of order $\mu_{k_\star}^{-1}$. The imaginary component grows faster than the real one because it does not feel any potential, so $\delta\mathcal{X}$ dominates the field fluctuation.

\vspace{2mm}\noindent
{\bf Domains of zero angular velocity and large spatial gradients.}
\vspace{-1mm}

\begin{figure}\centering
    \includegraphics[width=0.3\linewidth]{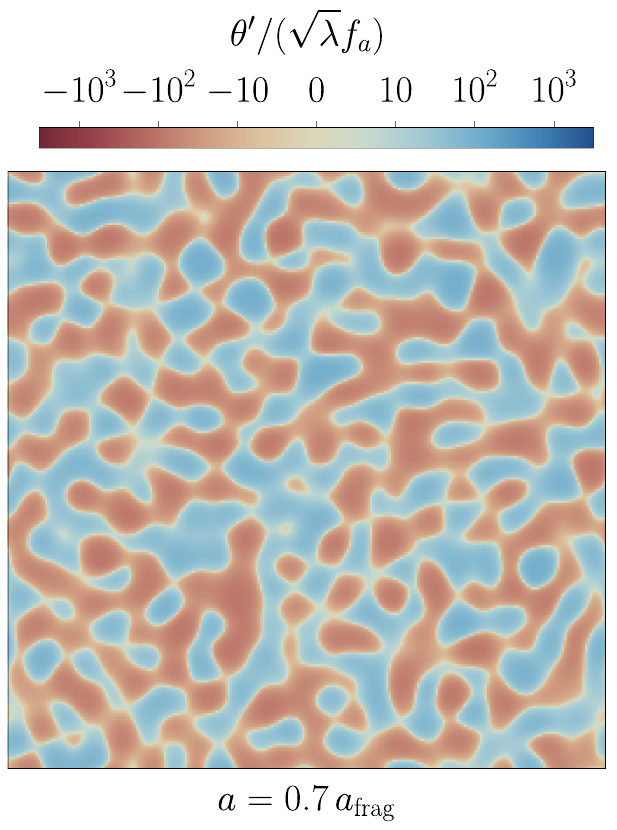}
    \includegraphics[width=0.3\linewidth]{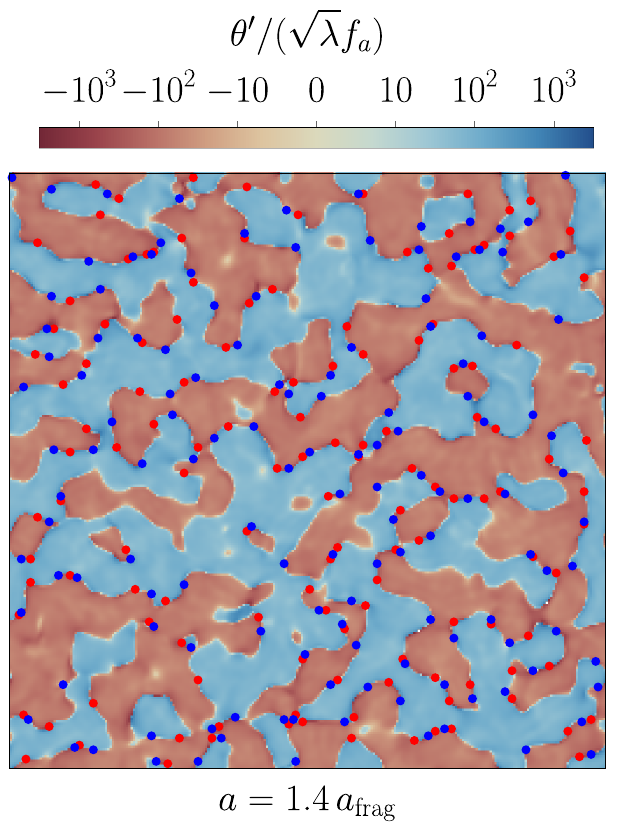}
    \includegraphics[width=0.3\linewidth]{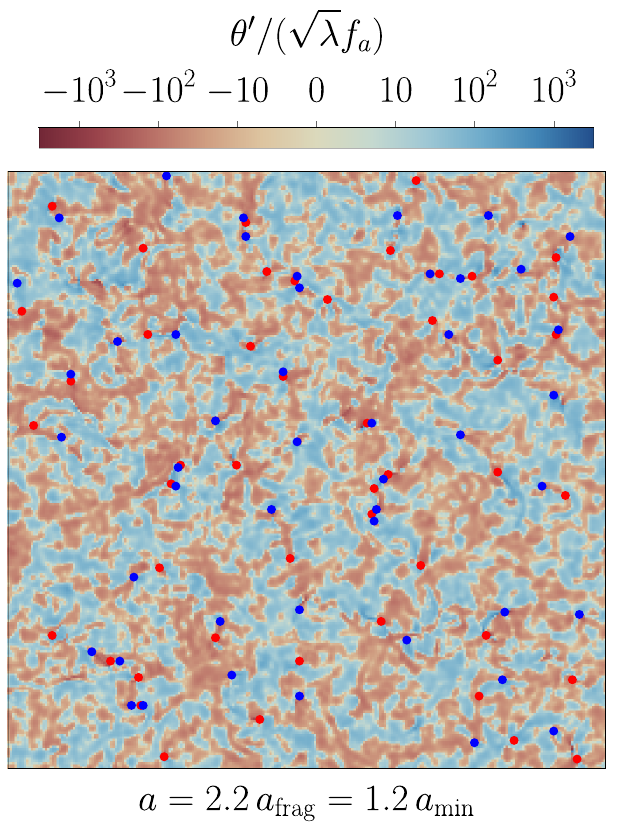}
    \caption{{\small Axion time derivative $\theta'=a(t)\dot{\theta}$ over a two-dimensional slice at three times as labeled at the bottom, for $\phi_i/f_a=100$.  While still in the perturbative regime (left panel), the field rotates in opposite directions ($\dot{\theta}\gtrless0$, blue and red) in domains of size $\sim\pi/k_\star$, separated by surfaces where $\dot{\theta}=0$. Once nonlinearities set in (center), string loops nucleate on the surfaces: red (blue) dots mark points where a string with winding number $n_w=(2\pi)^{-1}\oint\nabla\theta\cdot d\vec\ell=+1$ ($-1$) crosses the slice. At late times (right) the domain structure has dissolved into small-scale fluctuations. The produced windings `freeze out', giving rise to a string network. A \href{https://youtu.be/WvRb4dXH6ckn}{\textcolor{orange}{movie}} shows the full evolution.}}
    \label{fig:snapshots-2D}
\end{figure}

\noindent
While the fluctuations are still perturbative, a characteristic structure appears in the imaginary part $\delta\chi$ and in the axion $\delta\theta=\delta\chi/\phi=\delta\mathcal{X}/\varphi$. Both $\delta\chi$ and $\dot{\theta}$ vanish on two-dimensional surfaces separated by a fixed comoving distance $\sim\pi/k_\star$, set by the resonant momentum. The field rotates in opposite directions on either side of each surface, $\dot{\theta}\gtrless0$. The left panel of Fig.\,\ref{fig:snapshots-2D} shows this in a snapshot of a random realization taken during the linear stage. Once the dynamics become nonlinear, these surfaces seed axion strings (Sec.~\ref{sec:nonlinear}).

The origin of the surfaces is easiest to see as follows. The fluctuation spectrum is quickly dominated by the exponentially enhanced modes with $|\vec{k}|\simeq k_\star$. Since all of them share the same time dependence, Eq.\,\eqref{eq:M0} admits a separable solution $\delta\mathcal{X}=T(\tau)\,S(\vec{x})$, with
\begin{equation}\label{eq:eqTS}
    \left[\partial_\tau^2+k_\star^2+\lambda\phi_i^2\varphi_0^2(\tau)\right]T=0\,, \qquad \left(\nabla^2+k_\star^2\right)S=0\,.
\end{equation}
The first is a Mathieu equation. Its Floquet solution $T=P_{k_\star}(\tau)\,e^{\mu_{k_\star}\tau}$, with $P_{k_\star}$ periodic, grows exponentially. The second fixes the spatial profile once and for all, so the zeros of $\delta\mathcal{X}$ lie on static nodal surfaces. For a planar mode, the explicit form of $P_{k_\star}$ in Eq.\,\eqref{eq: P(z)} of App.~\ref{app:Mathieu}  gives
\begin{equation}\label{eq:deltaChi-domain}
    \delta\mathcal{X}(\tau,x)\propto\cos\!\left(c\sqrt{\lambda}\phi_i(\tau-\tau_i)+\pi/4\right)e^{\mu_{k_\star}(\tau-\tau_i)}\sin(k_\star x)\,,
\end{equation}
whose nodal planes are separated by $\pi/k_\star$. The axion velocity is then $\dot{\theta}=\mathcal{A}(\tau)\sin(k_\star x)$, with $\mathcal{A}(\tau)\propto -e^{\mu_{k_\star}\tau}\cos^{-2}\!\left(c\sqrt{\lambda}\phi_i(\tau-\tau_i)\right)/a(\tau)$.
Since $\mathcal{A}$ never changes sign, $\dot{\theta}$ vanishes on the nodal surfaces and has opposite signs on either side. The gradient behaves the other way round: $\nabla\theta\propto k_\star e^{\mu_{k_\star}(\tau-\tau_i)}\cos(k_\star x)$ is largest on the surfaces and vanishes midway between them (left panel of Fig.\,\ref{fig:snapshots-2D}). After a time $\sim1/\mu_{k_\star}$, these gradients reach $\sim\sqrt{\lambda}\phi_i$ (central panel). In App.~\ref{app:Mathieu} we show that these features, in particular the static domains, are independent of the initial conditions, and we work them out explicitly for a spherically symmetric configuration.

\vspace{2mm}\noindent
{\bf Fragmentation and backreaction.}\nopagebreak

\vspace{-1mm}
\noindent
The field fragments once $\langle\chi^2\rangle$ reaches the size
of the zero mode $\bar{\phi}^2(\tau)$ in Eq.\,\eqref{eq:phibar}. We have
\begin{equation}\label{eq:chi2-pert}
    \langle\chi^2\rangle = \frac{\phi_i^2}{a^2}\langle\delta\mathcal{X}^2\rangle
    = \int\frac{dk}{k}\,\Delta_\chi^2(k)\,e^{2\mu_k(\tau-\tau_i)}
    \simeq \frac{\Delta k}{k_\star}\,\Delta_\chi^2(k_\star)\,
      e^{2\mu_{k_\star}(\tau-\tau_i)} ,
\end{equation}
where $\Delta_\chi^2(k)$ is the power spectrum of $\chi$, defined by
$\langle\delta\chi^2\rangle\equiv\int d\log k\,\Delta_\chi^2(k)$ (if $\chi$
acquires sizable fluctuations during inflation,
$\Delta_\chi = H_{\rm inf}/2\pi$) and we approximated the integral as dominated
by momenta $k_\star$ in a range $\Delta k$. The fragmentation condition
$\langle\chi^2\rangle=\bar{\phi}^2$ is reached at
\begin{equation}
    \frac{a_{\rm frag}}{a_i}=\frac{\tau_{\rm frag}}{\tau_i}
    \simeq 1+\frac{\sqrt{\lambda}\phi_i}{2\mu_{k_\star}}
      \log\left[\frac{\phi_i^2/2}{\Delta_\chi^2(k_\star)|_{a=a_i}}\right] ,
      \label{eq:afrag}
\end{equation}
where the coefficient of the log is roughly $3.4$ for
$\mu_{k_\star}\simeq0.15\sqrt{\lambda}\phi_i$, and we approximated $\Delta k=2k_\star$, see Fig.~\ref{fig:Mathieu} (right). At this point
the field is fully inhomogeneous, and the resonant growth of both the real and imaginary fluctuations stops.

To study the evolution after fragmentation, it remains useful to track the zero modes $\phi_0=\langle\phi\rangle$ and $\chi_0=\langle\chi\rangle$, which continue to follow the homogeneous dynamics for some time. We write $\phi=\phi_0+\delta\phi$ and $\chi=\chi_0+\delta\chi$, where $\delta\phi$ and
$\delta\chi$ are no longer small.
The initial conditions have $\chi_0=\dot\chi_0=0$ and vanishing odd moments,
$\langle\delta\chi^{2n+1}\rangle=0$, because e.g. inflationary fluctuations do not favor positive over negative $\theta$ as the axion potential is
negligible. Crucially, these initial conditions are invariant under $\chi_0\to-\chi_0$ and $\delta\chi\to -\delta\chi$, and this symmetry is preserved by the average of the EoM. Hence
\begin{equation}
    \chi_0(a)=0 \quad \text{for all } a \, ,
\end{equation}
so
the homogeneous part of the field undergoes purely radial motion even after fragmentation. Setting $\chi_0=0$, the spatial average of the EoM for the real part is
\begin{equation}
\ddot\phi_0+3H\dot\phi_0+\lambda\Big[\big(\phi_0^2-f_a^2
+3\langle\delta\phi^2\rangle+\langle\delta\chi^2\rangle\big)\phi_0
+\langle\delta\phi^3\rangle+\langle\delta\phi\,\delta\chi^2\rangle\Big]=0 \, .
\label{eq:phidd0}
\end{equation}
The variance terms in Eq.\,\eqref{eq:phidd0}, proportional to $\langle\delta\phi^2\rangle$ and $\langle\delta\chi^2\rangle$, act as a positive effective mass through which the large fluctuations produced by parametric resonance backreact on the zero mode $\phi_0$. The zero mode is not simply moving in a modified potential, however: the last two terms of Eq.\,\eqref{eq:phidd0} are not negligible, because the evolution imprints non-Gaussianities on the real part, squeezing the field distribution along the imaginary direction. These three-point functions act as an external force on $\phi_0$ that oscillates in time together with $\phi_0$ itself. It periodically displaces the minimum of the effective potential away from zero and, on average, drains energy from the zero mode into the fluctuations. As we show in Sec.\,\ref{sec:nonlinear}, the net effect of the backreaction is to accelerate the descent of $\phi_0$ toward the valley relative to the homogeneous solution of Eq.\,\eqref{eq:phibar}, so that $\phi_0$ is trapped earlier than the homogeneous estimate $a_{\rm min}=a_i\phi_i/f_a$.

To understand the late-time behavior of $\phi_0$ (i.e., at $a\gg a_{\rm min}$), we look for approximately
time-independent solutions of Eq.\,\eqref{eq:phidd0}. Two are immediate:
$\phi_0=\pm f_a$ with $|\delta\phi|,|\delta\chi|\ll f_a$. These describe the
field settling into the left or right minimum, with small fluctuations associated with axion and radial-mode excitations, whose amplitude decreases with the expansion. As we discuss in Sec.\,\ref{sec:numberdensity}, these axions contribute to the dark matter.

There is a third time-independent solution of Eq.\,\eqref{eq:phidd0}:
$\phi_0=0$. This configuration is completely inhomogeneous, with
$\langle\delta\phi^2\rangle$ and $\langle\delta\chi^2\rangle$ of order $f_a^2$,
and requires the field to be statistically symmetric about $\phi=0$, i.e.\ all
odd correlators of $\phi$ vanish. It corresponds to a standard string
network, in which $\Phi(x)$ wraps the full bottom of the potential in space
except within string cores of size $m_r^{-1}$, where it sits at the top,
$\Phi(x)=0$ (in the literature following Ref.~\cite{Tkachev:1995md, Tkachev:1998dc}, this is referred to as a `non-thermal' restoration of the $U(1)$ symmetry).

In Sec.\,\ref{sec:nonlinear} we provide evidence that, even after parametric resonance, $\phi_0$ generically approaches $\pm f_a$ at $a/a_i\to\infty$, with the sign determined by $\phi_i$, just as in the case without resonance (right panel of Fig.\,\ref{fig:oscillations}). The way the field reaches $\pm f_a$, however, is not trivial: after fragmentation, a \emph{biased} string network forms and then decays. The network is biased in the sense that the phase $\theta$ preferentially takes values near $0$ or $\pi$, whereas an \emph{unbiased} network would have $\theta$ distributed uniformly around the circle $[-\pi,\pi)$.
Black lines in Fig.\,\ref{fig:oscillations} show the final value of $\phi_0$ as a function of $\phi_i$ after the strings decay, obtained via numerical simulations  (we use a flat spectrum with $\langle\delta\phi^2\rangle=\langle\delta\chi^2\rangle=0.1\,f_a^2$; the results depend on this only logarithmically). The band structure survives but is deformed, since the backreaction accelerates the damping of the zero mode. Isolated values of $\phi_i$ do give $\phi_0\to0$, but they are not generic: landing exactly at $\phi_0=0$
requires tuning $\phi_i$ to one of the boundaries between adjacent bands.
The nonlinear effects of parametric resonance therefore do not prevent the field from landing on one side; they instead only change the widths of the bands.

\vspace{2mm}\noindent
{\bf Long strings via the overshoot mechanism.}\nopagebreak

\vspace{-1mm}
\noindent
The discussion above applies when the initial radial displacement varies by much less than $f_a$ over scales larger than the Hubble distance $H_{\rm min}^{-1}$ at the time the field settles into the minimum (blue oval in Fig.\,\ref{fig:oscillations}). As we discuss in the companion paper~\cite{GNS2026DM}, this is the case if the displacement is generated by a nonminimal coupling to gravity. If instead the displacement varies by more than $f_a$, as for pure inflationary fluctuations, its distribution is wider than the bands (red oval): distant Hubble patches land on $\phi_0=+f_a$ and $\phi_0=-f_a$, and by continuity there are patches in between where $\phi_0=0$. Once these scales re-enter the horizon, a network of axion strings forms throughout the Universe. This is the `overshoot' mechanism, which operates also without parametric resonance~\cite{Lyth:1992tw,Gorghetto:2023vqu}: it would occur even if the field did not fragment, although parametric resonance, when relevant, may modify it. In particular, by the same argument that leads to biased strings from parametric resonance (see below), the strings formed in this way are likely biased as well, in which case they decay soon after horizon re-entry. The time of re-entry is set by the scale over which the initial displacement varies by $f_a$, i.e.\ by the origin of the displacement.

\section{Nonlinear evolution and transient strings}\label{sec:nonlinear}

To probe the dynamics beyond the analytic treatment of
Sec.~\ref{sec:radial-oscillations} and quantify the axion
abundance ultimately produced, we evolve numerically the EoM derived from
Eq.\,\eqref{eq:pot},
\begin{equation}\label{eq:EoM-Phi}
\ddot{\Phi}+3H\dot{\Phi}-\frac{1}{a^2}\nabla^2\Phi
+2\lambda\left(|\Phi|^2-\frac{f_a^2}{2}\right)\Phi=0 \, ,
\end{equation}
on a cubic lattice with $N^3=1024^3-2048^3$ grid points and periodic boundary conditions. The initial conditions at time $a\ll a_i$ are $\Phi=(\phi_i+i\chi_i)/\sqrt{2}$ with $\chi_i=0$, and $\dot{\Phi}_i=0$, with Gaussian
perturbations with flat spectra $\Delta_\phi^2=\Delta_\chi^2=\sigma^2$, as defined below Eq.\,\eqref{eq:chi2-pert}.
Rescaling $\Phi\to f_a\Phi$ and $(t,x)\to m_r^{-1}(t,x)$ leaves
Eq.~\eqref{eq:EoM-Phi} and the initial conditions with a single free parameter, $\phi_i/f_a$, which is  the only quantity we vary below, and fix $\sigma^2/f_a^2=0.1\ll1$ at $a=a_i$ (a smaller value of $\sigma^2$ only affects logarithmically the time of fragmentation, as shown in Eq. \eqref{eq:afrag}).

The evolution is constrained from both ends: the grid spacing $\Delta=L/N$, with $L$ the physical box size, must resolve the string cores and the radial-mode oscillations, both of order $m_r^{-1}$, while the box must contain a few Hubble patches to avoid finite-volume effects. Since the ratio $H^{-1}m_r$ grows as $a^2$, these requirements limit the latest time $a/a_i$ we can reach for a given $\phi_i/f_a$, and the largest displacement we can follow until the strings decay, $\phi_i/f_a=\mathcal{O}(10^3)$. We end simulations when $HL = 1.4$ and $m_r\Delta = 1$; we have verified that with these values finite-volume and lattice-spacing systematics are negligible (see e.g.~\cite{Gorghetto:2018myk,Gorghetto:2020qws} for a detailed analysis of this).

\begin{figure}
    \centering
    \includegraphics[width=0.485\linewidth]{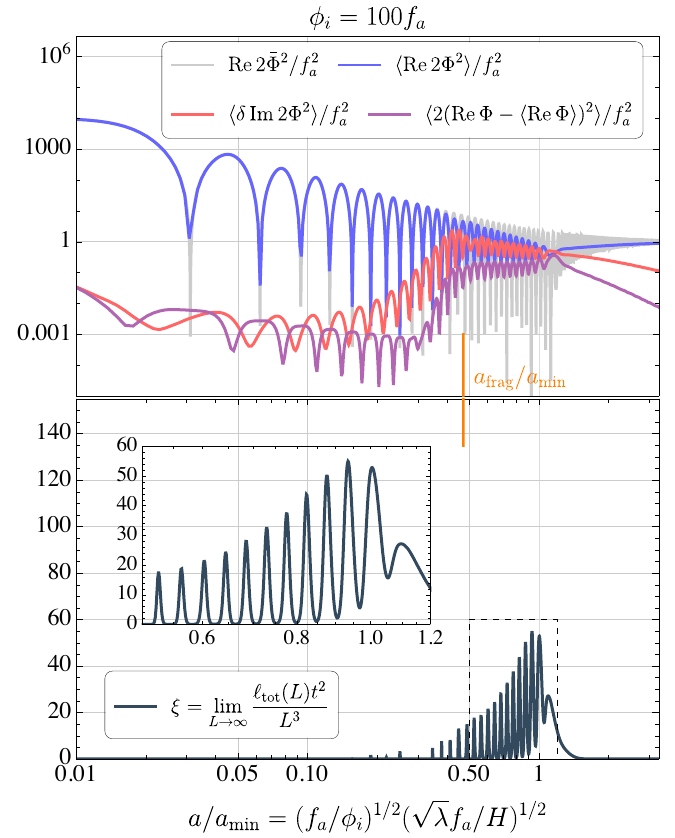} \ \ \
    \includegraphics[width=0.485\linewidth]{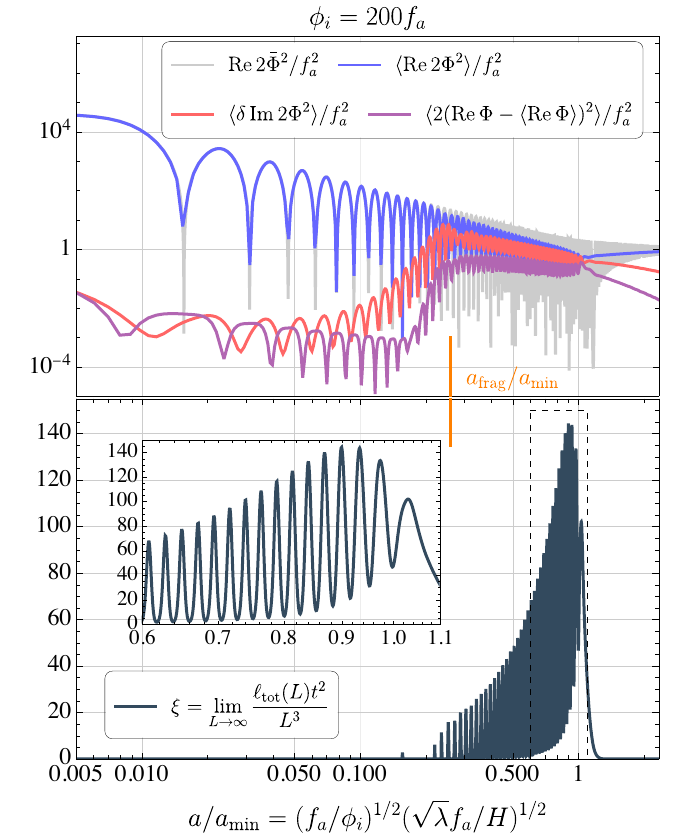} \ \ \
    \caption{\small {\bf\emph{Top:}} The variance of the real and imaginary parts of the complex scalar field computed via simulations (blue, red) and the homogeneous solution of the unperturbed equation of motion $\bar\Phi$ (gray) for $\phi_i/f_a=100$ and $200$. {\bf\emph{Bottom:}} Evolution of the number of strings per Hubble patch $\xi$. The orange segment indicates our estimate of the fragmentation time $a_{\rm frag}$ in Eq.\,\eqref{eq:afrag}. Once the fluctuations become nonlinear at $a>a_{\rm frag}$, their backreaction accelerates the descent of the zero mode to the minimum (compare the blue and gray lines).}
    \label{fig:variance-xi}
\end{figure}

The top panels of Fig.\,\ref{fig:variance-xi} show the evolution of the average field squared for $\phi_i/f_a=100$ and $200$, both with the full nonlinear dynamics (blue) and without perturbations from Eq.\,\eqref{eq:EoM-varphi} (i.e., the homogeneous case, gray). Time is parameterized by $a/a_{\rm min}$, where $a_{\rm min}$, given in Eq.\,\eqref{eq:aminoai}, is the scale factor at which the field reaches the minimum in the homogeneous case. The variances of the imaginary and real parts (red and purple) grow until the former is comparable to the zero mode, and then stop. This happens at the fragmentation time $a_{\rm frag}$ predicted by Eq.\,\eqref{eq:afrag} (orange tick). From this point on, the blue and gray curves diverge: as anticipated, the backreaction terms in Eq.\,\eqref{eq:phidd0} drive the field towards the minimum faster than the homogeneous solution of Eq.\,\eqref{eq:phibar}.

\vspace{2mm}\noindent
{\bf Periodic bursts of string loops.}

\begin{figure}
    \centering
    \includegraphics[width=0.3\linewidth]{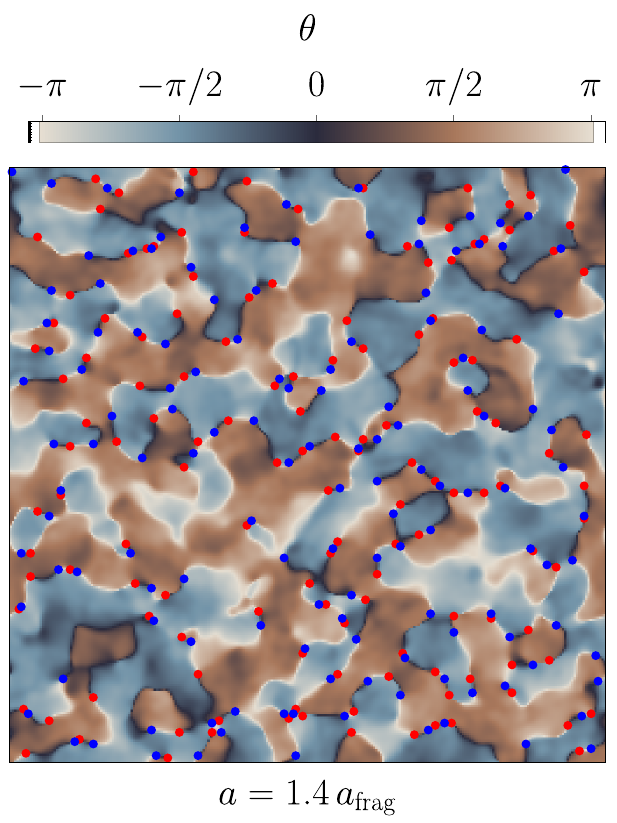}
    \includegraphics[width=0.3\linewidth]{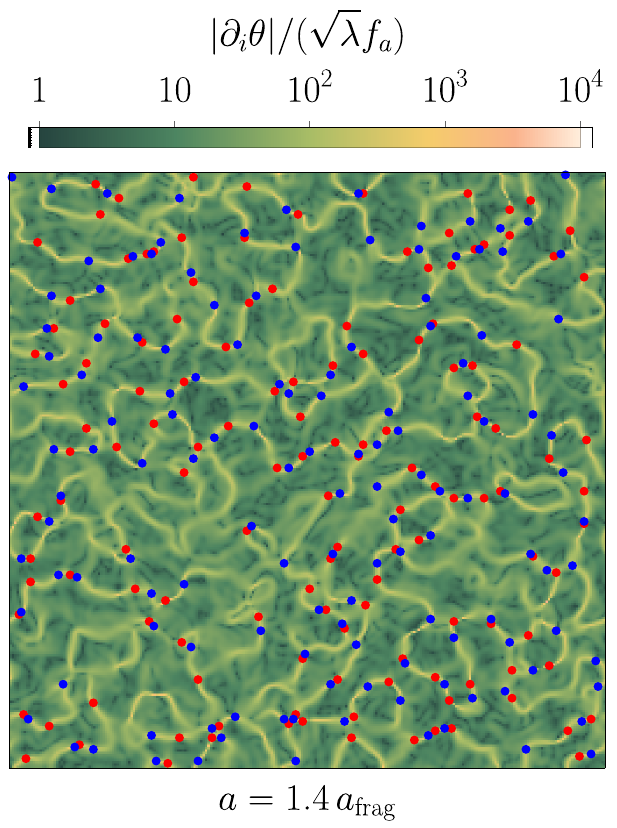}
    \includegraphics[width=0.3\linewidth]{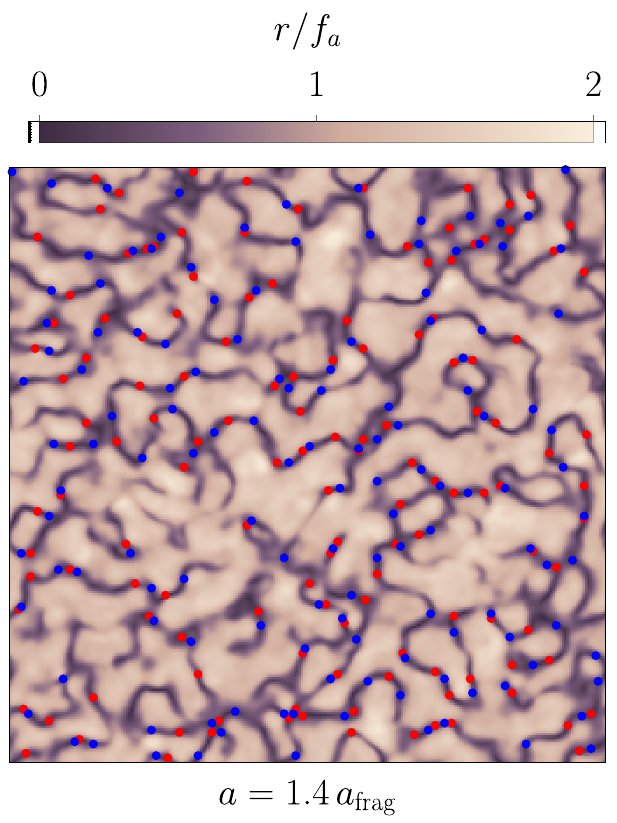}
    \caption{{\small Sections of the fields $\theta$, $|\partial_i\theta|$ and $r/f_a$. Red (blue) dots represent windings of the axion field $\theta$, corresponding to an intersection of the 1-dimensional string with the 2-dimensional slice.}}
    \label{fig:2d-theta-dtheta-r}
\end{figure}

\vspace{-1mm}
\noindent
Once the evolution is nonlinear,
the surfaces of vanishing $\dot{\theta}$ discussed in Sec.~\ref{sec:radial-oscillations} are no longer static and evolve due to the interplay between the now large real and imaginary part fluctuations (Fig.\,\ref{fig:snapshots-2D}, central and right panels). Crucially, each time the zero mode $\phi_0$ crosses the origin during its oscillations, the radial mode on these surfaces climbs locally to the top of the potential, $r(\vec{x})=0$. This is seen in the right panel of Fig.\,\ref{fig:2d-theta-dtheta-r} and follows from the radial EoM, $\ddot{r}-\nabla^2 r+r(|\nabla\theta|^2-\dot{\theta}^2)+\partial_r V=0\,$:
On the surfaces, $\dot{\theta}$ vanishes while the angular gradients are large, so $|\nabla\theta|^2-\dot{\theta}^2\gg \lambda f_a^2$. The radial--angular interaction therefore acts locally as a positive contribution to the effective square mass of $r$, which  overcomes $\partial_r V$ and drives the radial mode to $r\ll f_a$ on the surfaces (instead, when $\phi_0$ is far from the origin, $r$ does not vanish even on the surfaces).

Since windings of $\theta$ can only form where $r=0$, it is at these times and on these surfaces that string loops are nucleated; see blue and red points in Fig.~\ref{fig:2d-theta-dtheta-r}. As already noted in Ref.~\cite{Fedderke:2025sic} for a rotating $\Phi$, this mechanism is analogous to Schwinger pair production: Loops with a typical size of order the inverse resonant momentum are created wherever the local axion gradient exceeds the critical value $|\nabla\theta|\sim m_r$. Because the initial displacement $\phi_i$ is large, this threshold is exceeded repeatedly on the surfaces (central panel of Fig.\,\ref{fig:2d-theta-dtheta-r}). The resulting string density is shown in the bottom panels of Fig.\,\ref{fig:variance-xi}. This is quantified by the number of strings per Hubble patch, $\xi(t)=\lim_{l\to\infty}\ell_{\rm tot}(l)\,t^2/l^3$, where $\ell_{\rm tot}(l)$ is the total string length within a volume $l^3$. Loops are produced in bursts each time the zero mode crosses the origin, and collapse shortly afterwards because the zero mode is driven back to large field values. $\xi(t)$ increases at each burst, this can be understood assuming that the number of loops produced in a comoving volume and their comoving size are the same at each burst. This provides an estimate of the scaling of $\xi(t)\propto a^2$.

\vspace{2mm}
\noindent
{\bf Axion production and string formation.}

\vspace{-1mm}

\noindent
As the surfaces move and loops are created and annihilated, axion and radial-mode excitations are emitted. At these times both are strongly coupled to the nonlinear field. As discussed in Sec.~\ref{sec:numberdensity}, most of the emitted axions have wavelengths of order the size of the surfaces, $2\pi/k_{\star}$. The strings, however, also radiate modes with wavelengths of order $2\pi/m_r$, as visible in the snapshots of $\dot{\theta}$ and $\partial_i \theta$ in Figs.~\ref{fig:snapshots-2D} and~\ref{fig:2d-theta-dtheta-r}.

At early stages, $a \lesssim a_{\rm min}$, the nucleated loops are not ordinary strings: $\theta$ winds correctly around their cores, but the scalar field is not in its vacuum even far from them, and $|\dot{\theta}| \gtrsim \sqrt{\lambda} f_a$, see Fig.~\ref{fig:2d-theta-dtheta-r}. The windings can even move superluminally~\cite{Fedderke:2025sic}. As the zero mode oscillations come to an end, however, the field away from the loops increasingly settles into the vacuum globally, $r \sim f_a$. As a result, the surfaces where $r/f_a \ll 1$, and loops could form, propagate and annihilate, also disappear. Thus, loops created at this point can no longer meet, and charge conservation prevents them from simply disappearing.  Instead they `freeze out' and become the cores of standard global strings; this is  helped by $\dot{\theta}$ simultaneously vanishing locally. Therefore, for $a \gtrsim a_{\rm min}$ the formed windings give rise to a string network.

\begin{figure}
    \centering
    \includegraphics[width=0.45\linewidth]{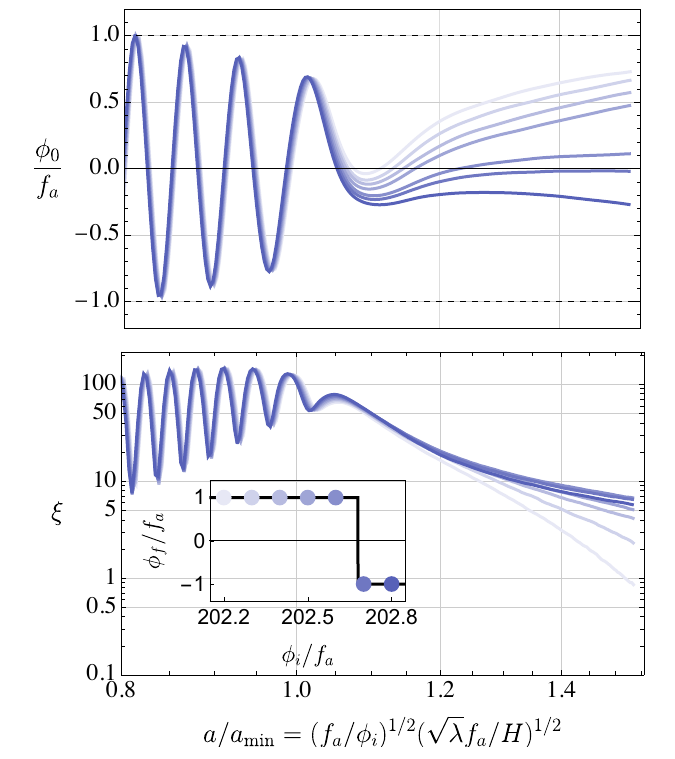}
    \includegraphics[width=0.43\linewidth]{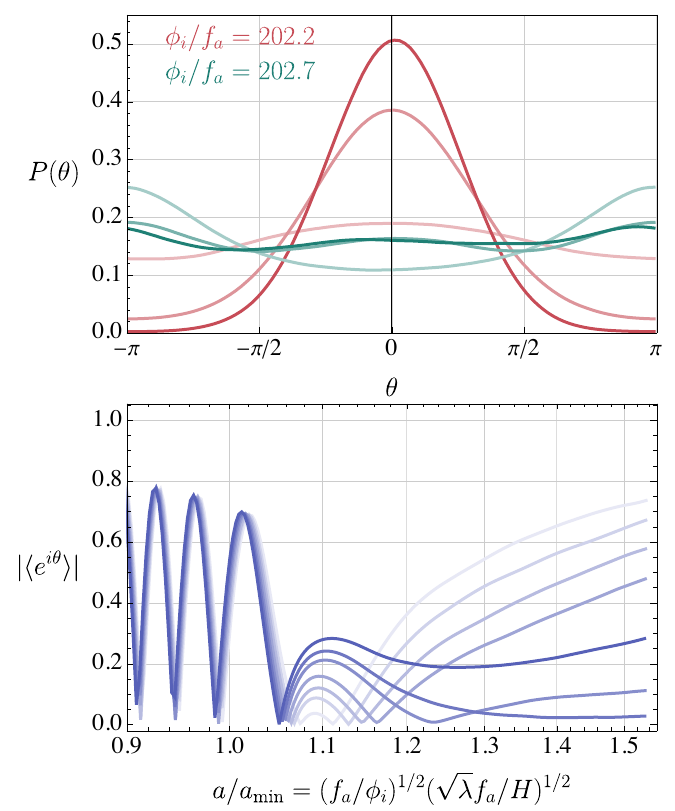}
    \caption{\small  {\bf\emph{Left:}} Evolution of the zero mode $\phi_0$ (top) and of the number of strings per Hubble patch $\xi$ (bottom) around $a\simeq a_{\rm min}$, for seven displacements $\phi_i/f_a\in[202.2,202.8]$ (from light to dark). The peaks of $\xi$ at $a\lesssim a_{\rm min}$ are the string bursts produced each time $\phi_0$ crosses the origin. The inset shows the vacuum $\phi_f=\pm f_a$ eventually selected, as a function of $\phi_i$. {\bf\emph{Right:}} Phase distribution $P(\theta)$ for $\phi_i/f_a=202.2$ and $202.7$ at $a/a_{\rm min}=1.14,\,1.3,\,1.5$, in increasingly darker colors (top), and bias parameter $\mathcal{B}=|\langle e^{i\theta}\rangle|$ for the same seven displacements as on the left (bottom).
In all cases $\phi_0$ tends to $\pm f_a$ rather than to $0$, so the network is biased.
For values of $\phi_i/f_a$ away from the transition, which occurs between $\phi_i/f_a=202.6$ and $202.7$, $P(\theta)$ quickly becomes peaked at $\theta=0$ or $\pi$ and $\mathcal{B}$ grows towards 1. Close to the transition, $P(\theta)$ takes longer to peak and $\mathcal{B}$ grows more slowly, but it does not vanish.
    }
    \label{fig:strings_bias}
\end{figure}

\vspace{2mm}
\noindent
{\bf Approaching the vacuum: biased cosmic strings.}

\vspace{-1mm}
\noindent
To understand how the field reaches the vacuum globally once the string network has formed, we first consider initial displacements $\phi_i/f_a\simeq200$. As we now discuss, at the end of the oscillations the zero mode $\phi_0$ settles at either $+f_a$ or $-f_a$. Consistent with the band structure in Fig.~\ref{fig:oscillations} (right), the selected vacuum alternates with $\phi_i$, flipping whenever $\phi_i/f_a$ changes by order one; $\phi_0\neq0$ means that the network is biased towards $\theta=0$ or $\pi$, so the strings eventually decay.

The approach to the vacuum, and hence the lifetime of the strings, is controlled by the negative mass term $-\lambda f_a^2|\Phi|^2$. This amplifies the fluctuations and randomizes the phase while $\phi_0$ oscillates near the origin, the more so the longer $\phi_0$ spends there before settling into a minimum. Since this time is quite sensitive to $\phi_i$, small changes in $\phi_i/f_a$ strongly affect the final configuration and the string evolution.

Fig.~\ref{fig:strings_bias} illustrates this point for seven displacements $\phi_i/f_a\in[202.2,202.8]$. We show the evolution of $\phi_0$, of the number of strings per Hubble patch $\xi$, of the angular distribution $P(\theta)$, and of a bias parameter that we define as $\mathcal{B}\equiv|\langle e^{i\theta}\rangle|$, which vanishes for a uniform distribution of $\theta$ and equals 1 when a single value is selected. As the inset shows, the selected vacuum flips between $\phi_i/f_a=202.6$ and $202.7$. Far from this transition (e.g.\ $\phi_i/f_a=202.2$), $\phi_0$ leaves the origin quickly after the last oscillation: $P(\theta)$ becomes sharply peaked at $\theta=0$, $\mathcal{B}$ grows towards 1, and $\xi$ drops rapidly. Close to the transition (e.g.\ $\phi_i/f_a=202.7$), $\phi_0$ remains near zero longer, $P(\theta)$ is nearly flat with only a weak preference for $\theta=\pi$, $\mathcal{B}$ stays small, and the network lives longer. Nevertheless, these configurations also retain a small bias that eventually grows at later times.
These results suggest the string networks produced by parametric resonance generically have $\xi\to0$ and $\mathcal{B}\to1$ as $a/a_i\to\infty$, with $\mathcal{B}\to0$ only for a discrete set of initial conditions.

The fact that $\phi_0$ oscillates around $\phi_0=0$ with an amplitude much smaller than the vacuum expectation value, $\phi_0/f_a\ll1$ (top-left panel of Fig.~\ref{fig:strings_bias}), does not mean that the field sits  near the top of the potential, about to undergo a tachyonic instability and therefore produce strings via the Kibble mechanism. Rather, the field is spread over the bottom of the potential, with a bias towards one direction, and only its spatial average is smaller than $f_a$.

\begin{figure}[t]
    \centering
    \includegraphics[width=.9\linewidth]{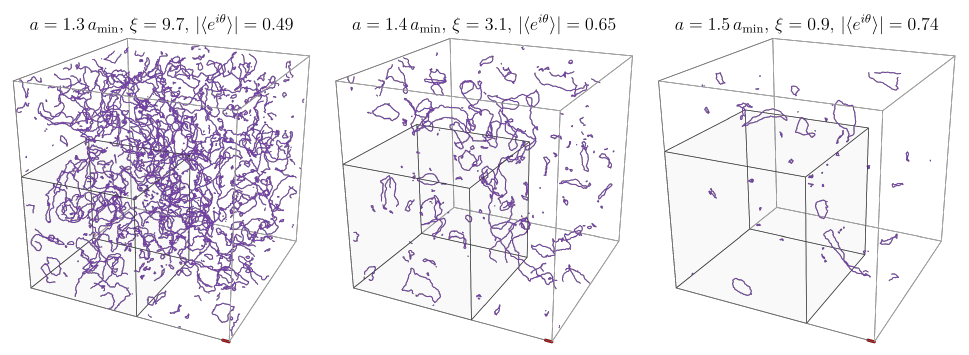}
    \includegraphics[width=.9\linewidth]{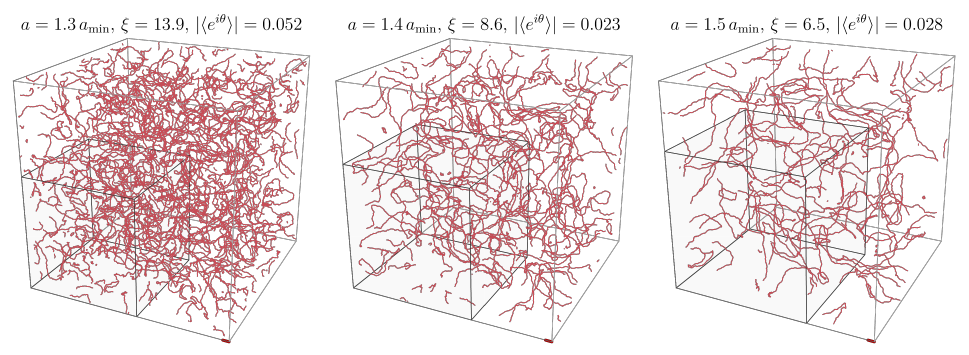}
    \caption{The string network formed via parametric resonance at three subsequent times for an initial displacement $\phi_i/f_a=202.2$ (first row) which lies far from the step, see inset in Fig. \ref{fig:strings_bias}, and $\phi_i/f_a=202.7$ (second row) closer to the step. The latter leads to a less biased network (see Fig.\,\ref{fig:strings_bias}), but both eventually decay. The box on the left corner represents the Hubble horizon, while the red segment on the right corner is the resonance scale. See also a \href{https://youtu.be/ursH53qaabQ}{\textcolor{orange}{movie}}.}
    \label{fig:string-snapshot}
\end{figure}

Fig.~\ref{fig:string-snapshot} shows the string network at three subsequent times after $a_{\rm min}$ for a strongly biased case ($\phi_i/f_a=202.2$, top row) and a weakly biased one ($\phi_i/f_a=202.7$, bottom row); see also a \href{https://youtu.be/ursH53qaabQ}{\textcolor{orange}{movie}}. In the latter, the network appears stable, but as discussed a small bias is present. In the context of a solution of the axion domain wall problem, Ref.~\cite{Kawasaki:2013iha} found a string network with $\xi= \mathcal{O}(1)$ in this setup; this is consistent with an initial condition close to the transition between two bands, where the network is only weakly biased and therefore long-lived.

\vspace{2mm}

\noindent
{\bf Large field displacements.}

\vspace{-1mm}
\noindent
The results above were obtained for relatively small displacements, $\phi_i/f_a=\mathcal{O}(100)$, and suggest that parametric resonance generically leads to transient string networks. Since much larger displacements are relevant in many contexts (e.g.\ axion dark matter), we now attempt to reconstruct the dynamics for $\phi_i/f_a\gg 100$.

\begin{figure}[t]
    \centering
    \includegraphics[width=1.\linewidth]{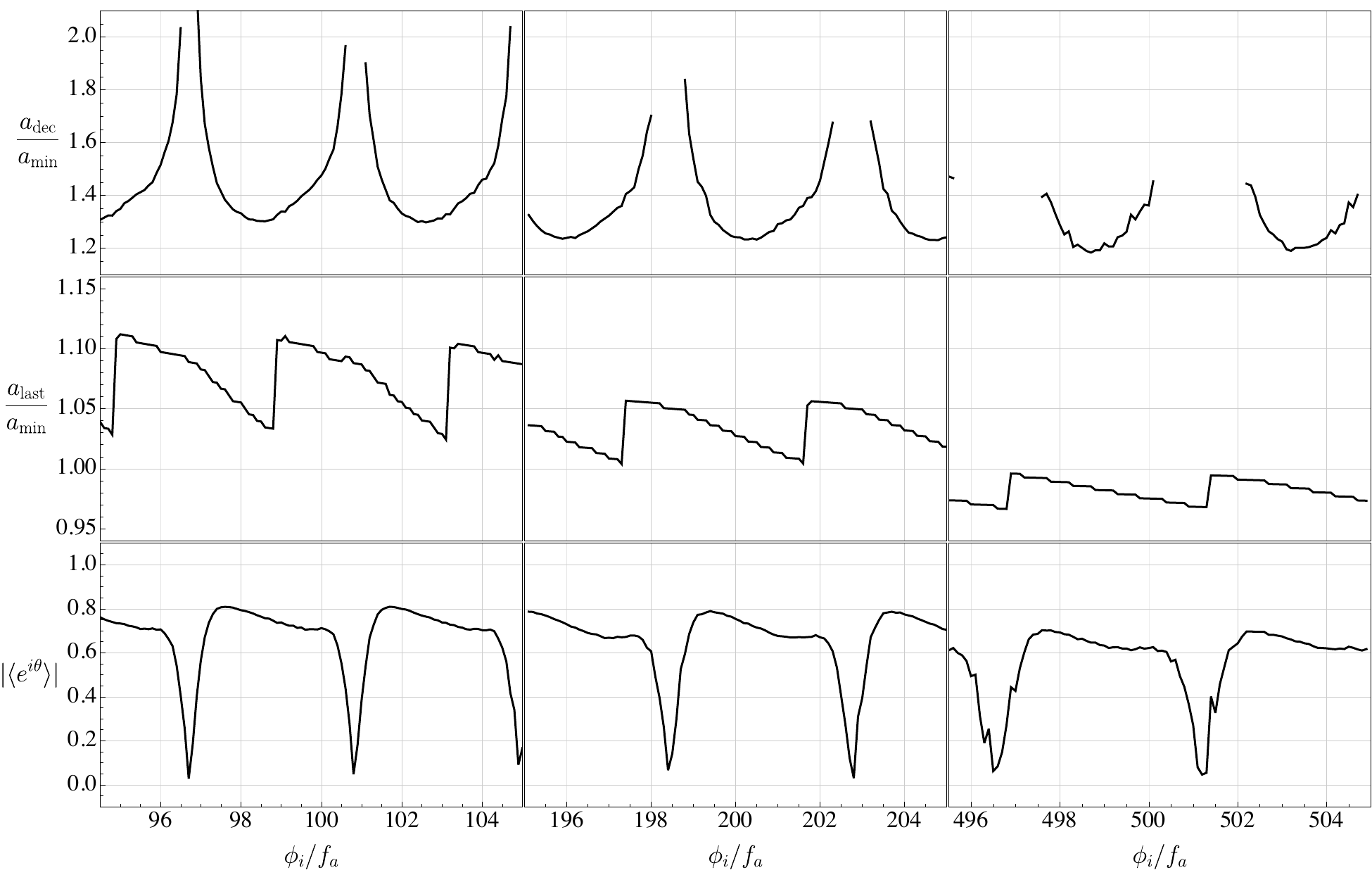}
    \caption{ \small Three quantities characterizing the transient string network, as a function of the initial displacement $\phi_i/f_a$, in three intervals centered at $\phi_i/f_a=100$, $200$ and $500$ (left, center and right columns). {\bf\emph{Top row:}} Scale factor $a_{\rm dec}$ at which the network is about to decay, defined by $\xi(a_{\rm dec})=0.5$, in units of $a_{\rm min}$, the scale factor at which the field reaches the minimum in the homogeneous case. Missing points correspond to weakly biased networks that have not yet decayed by the end of the simulation. {\bf\emph{Central row:}} Scale factor $a_{\rm last}$ of the last string burst. {\bf\emph{Bottom row:}} Bias $\mathcal{B}=|\langle e^{i\theta}\rangle|$ at $a=1.4\,a_{\rm min}$, after the last string burst. The spikes of $a_{\rm dec}$ coincide with the dips of $\mathcal{B}$, and correspond to the displacements where the final vacuum flips from $\phi_f=+f_a$ to $-f_a$; the pattern repeats with a period $\Delta\phi_i/f_a=\mathcal{O}(1)$. With increasing displacement, $a_{\rm dec}/a_{\rm min}$ and $a_{\rm last}/a_{\rm min}$ decrease: the network decays progressively earlier relative to the homogeneous result $a_{\rm min}$. The bias away from the dips also decreases with larger $\phi_i/f_a$.}
    \label{fig:large_field_behavior}
\end{figure}

The picture of Fig.~\ref{fig:strings_bias} persists for all the displacements we simulate: the selected vacuum and the bias keep alternating as $\phi_i/f_a$ varies by $\mathcal{O}(1)$. What changes with $\phi_i/f_a$ is the time at which the vacuum is reached. Fig.~\ref{fig:large_field_behavior} shows, in three windows around $\phi_i/f_a=100,\,200,\,500$, the decay time of the network $a_{\rm dec}$ (defined for simplicity by $\xi(a_{\rm dec})=0.5$), the time of the last string burst $a_{\rm last}$, and the bias parameter $\mathcal{B}$ at $a=1.4\,a_{\rm min}$. At the discrete displacements where the bias vanishes, the network lives longer than the simulation (spikes and gaps in the top row). Away from these, the network decays earlier relative to $a_{\rm min}$ as the displacement grows: the minimum of $a_{\rm dec}/a_{\rm min}$ over a period is $\simeq1.30,\,1.24,\,1.19$ in the three windows. This is mostly because the zero mode stops oscillating earlier, so that the last burst occurs at $a_{\rm last}/a_{\rm min}\simeq1.04,\,1.02,\,0.98$ at the same displacements. The lifetime of the network after the last burst is instead almost unchanged, $a_{\rm dec}/a_{\rm last}\simeq1.25,\,1.21,\,1.21$, i.e.\ less than a quarter of an e-fold. This holds even though the bias decreases mildly, $\mathcal{B}\simeq0.76,\,0.72,\,0.65$: a smaller bias would tend to delay the decay, but in this range the effect is not appreciable.

This is a consequence of the backreaction discussed below Eq.\,\eqref{eq:phidd0}: after fragmentation, the fluctuations drain energy from the zero mode $\phi_0$. Since the number of oscillations in the fragmented stage grows with $\phi_i/f_a$, so does the accumulated draining. As a result, at larger displacements the zero mode is trapped in a minimum earlier relative to $a_{\rm min}$, so $a_{\rm last}/a_{\rm min}$ decreases, and its amplitude at trapping is smaller relative to the fluctuations. In addition, the zero mode spends longer near the origin, where  the negative mass term amplifies the fluctuations and randomizes the phase. The phase variance $\langle\delta\theta^2\rangle$ is therefore larger and the bias smaller.

Overall, this effect changes the decay time of the string network only mildly, and $a_{\rm dec}\simeq a_{\rm min}$ remains a reasonable first approximation, at least for displacements away from the spikes of Fig.\,\ref{fig:large_field_behavior}, where the network has an $\mathcal{O}(1)$ bias. For these, we attempt an extrapolation to larger displacements using the minima of $a_{\rm dec}/a_{\rm min}$ in the three windows of Fig.\,\ref{fig:large_field_behavior}. Assuming a power law, $a_{\rm dec}/a_{\rm min}=\alpha\,(\phi_i/f_a)^{\beta}$, we find $\alpha\simeq1.7$ and $\beta\simeq-0.06$.\footnote{Since $\beta<0$, the extrapolation gives $a_{\rm dec}<a_{\rm min}$ at much larger displacements than those tested. This is not inconsistent: $a_{\rm min}=a_i\phi_i/f_a$ is only the homogeneous estimate, and what matters is when the fragmented field actually reaches the minimum.} Since this rests on three points with $\phi_i/f_a\lesssim 500$, it should be regarded as indicative only. The estimate does not apply near the spikes, where $\phi_0$ ends its last oscillation close to the origin and the network is weakly biased and long-lived. The evolution of such configurations may resemble that of domain-wall networks with a small population bias; see e.g. Refs.\,\cite{Correia:2018tty,Kitajima:2023kzu,Gonzalez:2022mcx,Coulson:1995nv,Larsson:1996sp,Lalak:1997vb,Correia:2014kqa,Correia:2018tty,Krajewski:2021jje,Barbini:2026edx}.

\begin{figure}[t]
    \centering
    \includegraphics[width=.75\linewidth]{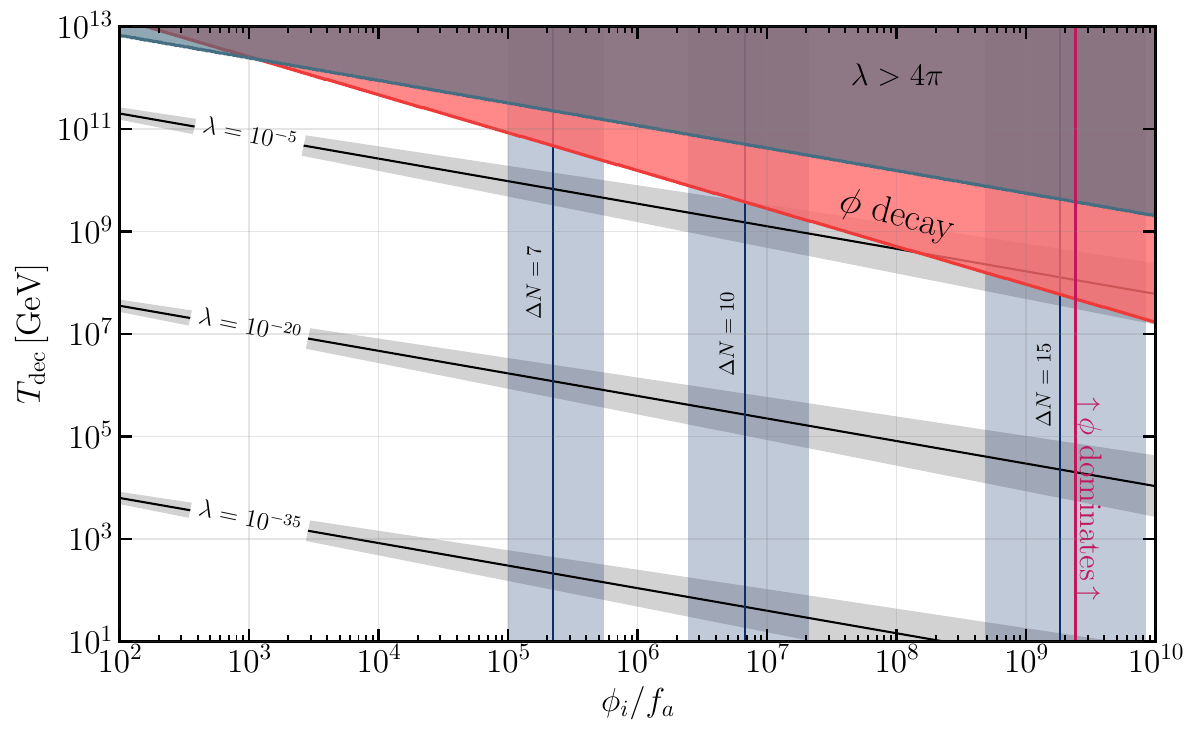}
    \caption{{\small Temperature at which the strings decay, Eq.\,\eqref{eq:Tdec}, as a function of the initial displacement, for $f_a=10^{9}\,{\rm GeV}$ and three values of $\lambda$. Solid lines use the extrapolation $a_{\rm dec}/a_{\rm min}=\alpha(\phi_i/f_a)^{\beta}$ with $\beta=-0.06$; the shaded bands indicate its uncertainty at large $\phi_i/f_a$, estimated by varying $\beta$ between $0$ and $-0.12$.  Vertical bands are contours of the number of e-folds $\Delta N$ during which strings (mostly in the form of loop bursts) are present, Eq.\,\eqref{eq:DeltaN}; their width again spans the two choices of $\beta$. In the purple region the quartic self-interaction is non-perturbative, $\lambda>4\pi$; in the red region the radial mode decays into axions before reaching the minimum; to the right of the magenta line the field dominates the energy density of the Universe at the onset of the oscillations.}}
    \label{fig:Tdec}
\end{figure}

\vspace{2mm}
\noindent
{\bf Temperature of string decay.}\nopagebreak
\vspace{-1mm}

\noindent
Assuming that the approximate fit $a_{\rm dec}/a_{\rm min}=\alpha(\phi_i/f_a)^\beta$ can be extrapolated to $\phi_i/f_a\gg500$, we can estimate the temperature of the Universe when the strings decay, at least for displacements away from the spikes in the top row of Fig.\,\ref{fig:large_field_behavior}. The temperatures at the onset of the oscillations and at the time when the homogeneous solution reaches the minimum are $T_i\simeq[90/\pi^2g_*(T_i)]^{1/4}(\sqrt{\lambda}\,\phi_iM_{\rm Pl})^{1/2}$ and $T_{\rm min}\simeq T_i f_a/\phi_i$, respectively. Thus, the strings decay at
\begin{equation}
T_{\rm dec}\simeq 8\times10^{8}\,{\rm GeV}
\left(\frac{\lambda}{10^{-10}}\right)^{1/4}
\left(\frac{f_a}{10^{9}\,{\rm GeV}}\right)^{1+\beta}
\left(\frac{10^{13}\,{\rm GeV}}{\phi_i}\right)^{\frac12+\beta} .
\label{eq:Tdec}
\end{equation}
The number of e-folds during which the strings are present (mostly in the form of periodic loop bursts) is
\begin{equation}
\Delta N=\log\frac{a_{\rm dec}}{a_{\rm frag}}\simeq
\log\alpha+(1+\beta)\log\frac{\phi_i}{f_a}
-\log\left[1+\frac{\sqrt{\lambda}\phi_i}{2\mu_{k_\star}}
\log\frac{\phi_i^2/2}{\Delta^2_\chi(k_\star)}\right],
\label{eq:DeltaN}
\end{equation}
where we used Eq.\,\eqref{eq:afrag}.

Fig.\,\ref{fig:Tdec} shows $T_{\rm dec}$ for $f_a=10^{9}\,{\rm GeV}$ and different choices of $\lambda$ (black lines). Solid lines use the extrapolation of Eq.\,\eqref{eq:Tdec} with $\alpha=1.7$ and $\beta=-0.06$. To convey the large uncertainty of this result, we assume an $\mathcal{O}(1)$ error on $\beta$ and show as bands the range $-0.12\le\beta\le0$. For $\beta=0$ the strings decay when the homogeneous solution reaches the minimum, up to the constant factor $\alpha$, which amounts to neglecting the dependence of the backreaction on $\phi_i/f_a$. The systematic error is likely larger, since $a_{\rm dec}$ at $\phi_i/f_a\gg500$ is neither under analytic control nor directly testable. In any case, the decay temperature is insensitive to the precise decay time as long as $|\beta|\ll1$.

In Fig.\,\ref{fig:Tdec}, the purple region is where the quartic self-interaction is nonperturbative ($\lambda>4\pi$). In the red region, the radial mode decays into axions before the field reaches the minimum: for $\lambda=\mathcal{O}(1)$ and large displacements, the perturbative decay rate at $a_{\rm min}$, $\Gamma_{r\to aa}=m_r^3/(32\pi f_a^2)$, exceeds $H_{\rm min}$. This rate is computed for a homogeneous field and is only indicative since our field is fragmented. Finally, to the right of the magenta line the energy density of the field dominates over the radiation bath before the oscillations start.

\section{Axions from parametric resonance} \label{sec:numberdensity}
Once the strings have decayed, the field oscillates locally around the minimum and its degrees of freedom are the axion $\theta$ and the radial mode $r$. We can then compute the energy density and spectrum of the axions produced by parametric resonance. As discussed in our companion paper~\cite{GNS2026DM}, both are important for phenomenology: the abundance determines whether these axions can be the dark matter, and the spectrum how warm they are.

The total energy density of $\Phi$ is
\begin{equation}\label{eq:rho}
\rho=\langle|\dot\Phi|^2+a^{-2}|\nabla\Phi|^2+V\rangle \, .
\end{equation}
We split it as $\rho=\rho_a+\rho_r$, with $\rho_a=\langle \tfrac12 r^2(\dot\theta^2+a^{-2}|\nabla\theta|^2)\rangle$ and $\rho_r=\langle \tfrac12\dot r^2+\tfrac12 a^{-2}|\nabla r|^2+V(r)\rangle$ the energy in axions and radial modes respectively. While the field is far from the vacuum, $\rho_a$ also contains the interaction energy. Using a loose terminology, we nevertheless refer to it as the axion energy at all times, since the interaction energy vanishes once $r$ settles to $f_a$.

The axion energy spectrum $\partial\rho_a/\partial k$ is defined by $\rho_a\equiv\int dk\,\partial\rho_a/\partial k$.\footnote{Explicitly, $\partial\rho_a/\partial k=k^{2}(2\pi L)^{-3}\int d\Omega_k\,|\tilde F(\vec k)|^{2}$, where $L$ is the box length and $\tilde F$ is the Fourier transform of the local axion energy density $F=\tfrac12 r^2(\dot\theta^2+a^{-2}|\nabla\theta|^2)$; see e.g.~\cite{Gorghetto:2018myk}.} The number density per unit momentum follows as $\partial n_a/\partial k\equiv\omega_k^{-1}\,\partial\rho_a/\partial k$, where the energy of an axion is simply $\omega_k=k/a$ since the axion potential is negligible at production (for the QCD axion it becomes relevant only at $T\lesssim \Lambda_{\rm QCD}$), so the axions are relativistic. Their number density is $n_a=\int dk\,\partial n_a/\partial k$.

\begin{figure}[t]
    \centering
    \includegraphics[width=.435\linewidth]{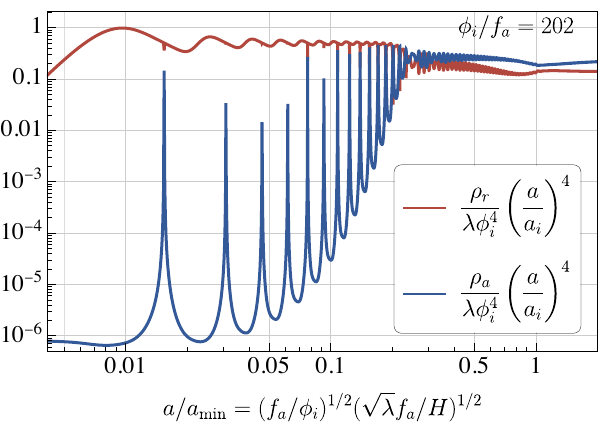} \ \,
    \includegraphics[width=.49\linewidth]{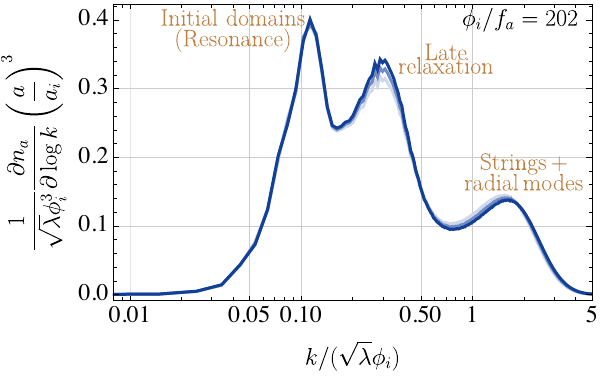}
     \caption{ {\small
     {\bf\emph{Left:}} Evolution of the comoving radial mode and axion energy densities, $\rho_r$ and $\rho_a$ (red and blue). The resonance transfers energy from $\rho_r$ to $\rho_a$ until the two become comparable, shortly after fragmentation; both then redshift approximately as radiation. The spikes of $\rho_a$ at the zero crossings of $\phi_0$ are not axion production: there the polar decomposition assigns the radial kinetic energy to $\theta$ (see text). {\bf\emph{Right:}} Comoving axion number spectrum after the field has settled into the minimum, at $a/a_{\rm min}=1.45,\,1.49,\,1.54$ (light to dark); the overlap of the curves shows that it has converged. Each peak is labeled by the stage that produces it.
     }}
    \label{fig:axion-and-radial-mode-number-density-evolution}
\end{figure}
\vspace{2mm}
\noindent
{\bf Axion production.}

\vspace{-1mm}
\noindent
Fig.~\ref{fig:axion-and-radial-mode-number-density-evolution} (left) shows the evolution of $\rho_r$ and $\rho_a$, multiplied by $(a/a_i)^4$ to factor out the redshift. Initially, the fluctuations of the imaginary part are small and $\rho_r$ coincides with the energy of the real part, except near $\phi_0=0$. It is conserved per comoving volume, $\rho_r a^4={\rm const}$, only on average over an oscillation: the equation of state $w=(\dot r^2/2-V)/(\dot r^2/2+V)$ of a homogeneous field in a quartic potential changes between $w=+1$ (at the zero crossings, $\rho_r$ is all kinetic) and $-1$ (at the turning points, $\rho_r$ is all potential), averaging to $1/3$ over a period. This produces the oscillations of $\rho_ra^4$ in the figure, whose relative size, $\sim H/\omega\propto a_i/a$, decreases with time.

The resonance transfers energy from the radial mode to the angular fluctuations until the two become comparable, shortly after fragmentation. Between the spikes, $\rho_a$ grows smoothly at the rate $2\mu_{k_\star}$. The spikes themselves, which occur at each zero crossing of $\phi_0$ and reach at most the radial kinetic energy, do not correspond to axion production. They are due to the polar decomposition: the quantity $r^2\dot\theta^2=(\phi\dot\chi-\chi\dot\phi)^2/r^2$ is suppressed by $\delta\chi^2/\phi_0^2$ for $|\phi_0|\gg|\delta\chi|$, but approaches $\dot\phi_0^2$ for $|\phi_0|\lesssim|\delta\chi|$, so that the radial kinetic energy is temporarily attributed to $\rho_a$ as $\phi_0$ crosses zero. The spikes widen as $\delta\chi$ grows, since the field spends longer within $|\phi_0|\lesssim|\delta\chi|$. After fragmentation, both $\rho_r$ and $\rho_a$ scale approximately as radiation: the axions are massless, and the radial modes are produced relativistically and become nonrelativistic much later.

\vspace{2mm}
\noindent
{\bf Spectrum evolution.}

\vspace{-1mm}

\begin{figure}[t]
    \centering
    \includegraphics[width=1.0\linewidth]{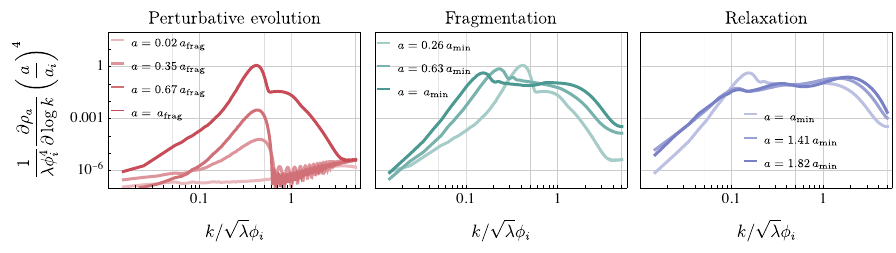}
    \caption{{\small Evolution of the axion energy spectrum, in the three stages of the dynamics, for $\phi_i=202f_a$. {\bf\emph{Left:}} In the perturbative regime, unstable modes at  $k_\star\simeq0.47\sqrt{\lambda}\phi_i$ grow exponentially out of the flat initial spectrum. {\bf\emph{Center:}} After fragmentation the resonance peak drifts towards the IR, while the string bursts populate momenta $k\sim\sqrt{\lambda}\phi_i$. {\bf\emph{Right:}} As the field relaxes to the minimum, the nonlinearities of the full Mexican-hat potential transfer part of the infrared peak to intermediate momenta, $k\simeq0.3\sqrt{\lambda}\phi_i$, and the decay of the strings and of the radial modes builds up the ultraviolet peak.}}
     \label{fig:axion-energy-density-evolution}
\end{figure}

\noindent Fig.~\ref{fig:axion-and-radial-mode-number-density-evolution} (right) shows the axion number density spectrum per comoving volume, $(a/a_i)^3\,\partial n_a/\partial\log k$, as a function of the comoving momentum, at three subsequent times after the field has settled into the minimum. The overlap of the three curves shows that the spectrum has converged and $n_a$ is conserved by the expansion once production stops. The three-peak structure of $\partial n_a/\partial\log k$ can be understood by following the evolution of the axion spectrum during the three stages introduced in Sec.~\ref{sec:radial-oscillations}: the perturbative stage, fragmentation, and relaxation towards $\phi_0 = \pm f_a$ (Fig.~\ref{fig:axion-energy-density-evolution}).

\noindent
While the fluctuations are perturbative, the axion is $\theta\simeq\delta\chi/\phi_0$, and its spectrum grows exponentially inside the first instability band of Eq.\,\eqref{eq:Mathieu}, around $k_\star\simeq0.5\sqrt{\lambda}\phi_i$ (Fig.\,\ref{fig:axion-energy-density-evolution}, left). The position and width of the band are consistent with the Floquet analysis of Fig.\,\ref{fig:Mathieu}.

At $a\simeq a_{\rm frag}$, Eq.\,\eqref{eq:afrag}, the variance of the fluctuations becomes comparable to $\phi_0^2$ and the resonant growth stops. Nonlinear interactions then populate modes outside the instability band, with two effects (Fig.\,\ref{fig:axion-energy-density-evolution}, center). First, the resonance peak moves progressively towards the IR, with comoving momentum roughly following $k_\star\sim0.5\,(a/a_{\rm frag})^{-0.8}\sqrt{\lambda}\phi_i$, from $a=a_{\rm frag}$ on. For large displacements this becomes much smaller than the constant value $k_\star\simeq0.5\sqrt{\lambda}\phi_i$ of the linear regime. The shift arises because the variance of the fluctuations acts as an additional mass term that moves the resonance band to lower momenta; in App.~\ref{app:Mathieu} we show that it is reproduced by the Hartree approximation. Second, modes are also populated at physical momenta of order the effective radial mass, $k/a\sim\sqrt{V'(\phi)/\phi}=\sqrt{\lambda}\phi$, which corresponds to the same comoving momentum $k\sim\sqrt{\lambda}\phi_i$ throughout the fragmented stage. We associate this component with the string bursts discussed in Sec.~\ref{sec:nonlinear}.

Once the zero mode $\phi_0$ has lost enough energy through Hubble friction and the transfer to fluctuations, it relaxes towards $\pm f_a$. During this stage the evolution is sensitive to the full Mexican-hat potential, and the nonlinearities arising from the negative mass term and the cubic term transfer energy from the IR peak formed earlier to higher momenta, of order $k/a\sim\sqrt{\lambda}f_a$ at $a\simeq a_{\rm min}$; see Fig.\,\ref{fig:axion-energy-density-evolution} (center and right) and Fig.\,\ref{fig:axion-and-radial-mode-number-density-evolution}. In particular, the IR peak is partly depleted and a second peak develops at intermediate momenta, $k\simeq0.3\sqrt{\lambda}\phi_i$.\footnote{This transfer can be understood qualitatively as follows. At $a\simeq a_{\rm min}$ the gradient energy is $a^{-2}|\nabla\Phi|^2\simeq a_{\rm min}^{-2}k_\star^2f_a^2\simeq[0.5\,(a_{\rm min}/a_i)^{-0.8}]^2\lambda f_a^4$, much smaller than the self-interaction energy $V\simeq\lambda f_a^4$ of a field displaced by order $f_a$. The gradient therefore cannot balance the self-interactions, and the modes are accelerated until their gradient energy becomes comparable to the self-interaction energy. This happens at physical momenta $k/a_{\rm min}\simeq\sqrt{\lambda}f_a$, i.e.\ at comoving momentum $k\simeq\sqrt{\lambda}\phi_i$. A similar effect increases the typical momentum of the axions in the post-inflationary scenario during the QCD phase transition~\cite{Gorghetto:2024vnp}.} This can be interpreted as a conversion of many particles of low momentum into fewer particles of larger momentum, so that the number density produced during the quartic-dominated regime is not conserved but reduced. The amplitude of the second peak, and the size of this effect, depend on how long $\phi_0$ stays near the origin, where the effective mass of the fluctuations is negative, and change non-monotonically with $\phi_i/f_a$.

Finally, as the radial mode relaxes to $f_a$, at $a\gtrsim a_{\rm min}$, the biased strings decay into radial modes and axions of energy $\sim m_r$. In addition, part of the energy of the radial modes is slowly transferred to axions through the coupling $r^2\partial_\mu\theta\,\partial^\mu\theta/2$. Together, these processes produce the third (most UV) peak in the right panels of Figs.\,\ref{fig:axion-and-radial-mode-number-density-evolution} and\,\ref{fig:axion-energy-density-evolution}.

\vspace{2mm}
\noindent
{\bf Axion number density.}

\begin{figure}[t]
    \centering
    \includegraphics[width=0.7\linewidth]{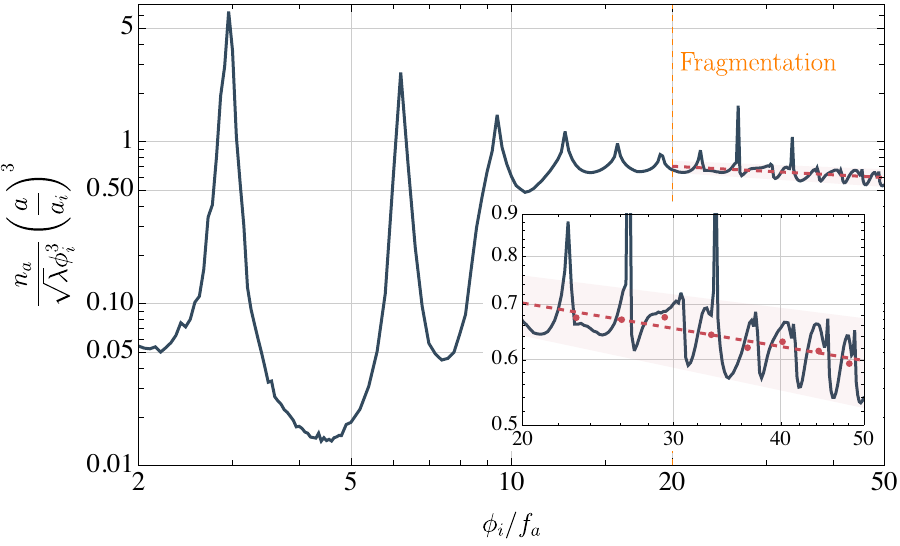}
    \caption{    {\small Number density of the axions produced by parametric resonance, calculated at the end of the simulations, as a function of the initial displacement. The field fragments before reaching the minimum only to the right of the dashed orange line. The peaks lie at the transitions between adjacent bands, where the string network is weakly biased and has not yet decayed; there $n_a$ has not converged in time, while elsewhere it has.  The red dots in the inset are averages over one period in $\phi_i/f_a$, from one minimum to the next, excluding the peaks. The dashed line is the power-law fit     and the band its uncertainty. Relative to the estimate $\sqrt{\lambda}\phi_i^3(a_i/a)^3$, the results are consistent both with a constant $n_a$ and with a slow decrease with $\phi_i/f_a$, with a slight preference for the latter.}   }
    \label{fig:number_density}
\end{figure}

\vspace{-1mm}
\noindent A simple estimate of the final axion number density follows from the fact that the axion and the radial mode mix as the field becomes nonperturbative, so that an order-one fraction of the radial energy goes into axions, $\rho_a\sim\rho_r\sim\lambda\phi_i^4(a_i/a)^4$~\cite{Co:2017mop}. Naively, the axion modes are populated at comoving momenta $k\sim\sqrt{\lambda}\phi_i$, i.e.\ $\omega_k\sim\sqrt{\lambda}\phi_i\,a_i/a$, which gives $n_a\sim\rho_a/\omega_k\sim\sqrt{\lambda}\phi_i^3(a_i/a)^3$. This is also of the order of the number density $n_r$ of radial modes.

As we saw, however, nonlinearities play an important role after fragmentation, moving part of the spectrum to the UV, and are likely to change this prediction. We parametrize the deviation from the estimate by a dimensionless coefficient $\kappa$, defined through
\begin{equation}
    n_a(t)\equiv\kappa\sqrt{\lambda}\phi_i^3\left(\frac{a_i}{a(t)}\right)^3 ,
\end{equation}
where $t\gg t_{\rm min}$ is any time after which the axion number per comoving volume is conserved.

Fig.\,\ref{fig:number_density} shows $n_a$ extracted from simulations with $2\le\phi_i/f_a\le50$. Two features are apparent. First, $n_a$ has sharp peaks that recur with the same periodicity in $\phi_i/f_a$ as the bands of Fig.\,\ref{fig:oscillations} (right). They occur at the transitions between adjacent bands, where $\phi_0$ ends its last oscillation close to the origin and the string network is weakly biased and long-lived (Sec.~\ref{sec:nonlinear}). For these displacements the network has not decayed by the end of the simulation, so part of the energy counted in $\rho_a$ is still stored in strings and interactions, and the corresponding values of $n_a$ have not yet converged.

Second, the field fragments only for $\phi_i/f_a\gtrsim20$; below this value the estimate above does not apply. To quantify the number density in this range, we average $n_a(a/a_i)^3$ over each period $\Delta\phi_i/f_a\simeq4$, from one minimum of $n_a$ to the next, excluding the peaks. A power-law fit to these averages (red points in the inset of Fig.\,\ref{fig:number_density}), $\kappa=\kappa_0(\phi_i/f_a)^\gamma$, gives $\kappa_0=1.18(4)$ and $\gamma=-0.17(12)$ for $20\lesssim\phi_i/f_a\le50$, i.e.\ $\kappa\simeq0.6$--$0.7$ in the simulated range. The data are consistent with a slow decrease with $\phi_i/f_a$, which could arise if rescattering during the fragmented stage~\cite{Tkachev:1995md}, whose duration grows with $\phi_i/f_a$, also pushes energy to the UV. Over the range simulated, however, a constant $\kappa$ is not excluded.

\begin{figure}[t]
    \centering
    \includegraphics[width=1.\linewidth]{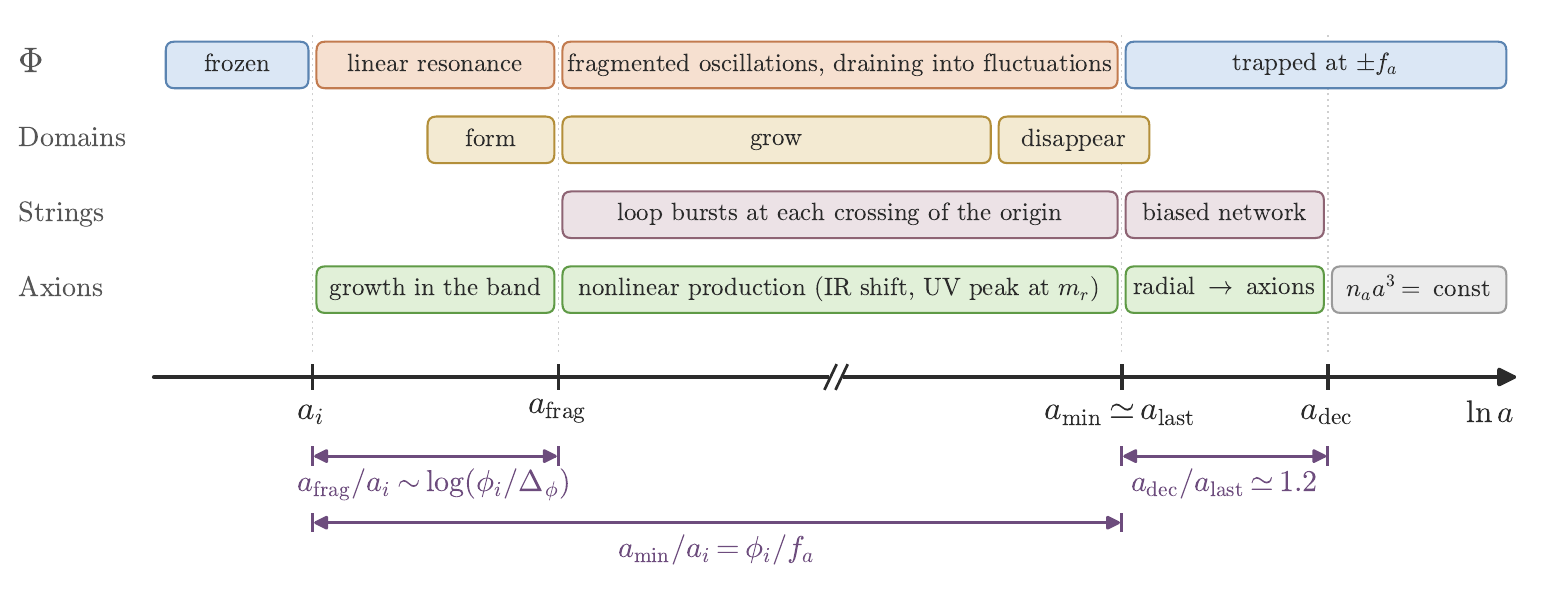}
    \caption{\small  Summary of the Peccei-Quinn field dynamics. $\Delta_{\phi}$ is the size of the initial perturbation.}
    \label{fig:sketch}
\end{figure}

\section{Summary}\label{sec:summary}

We have studied the early cosmology of a Peccei--Quinn complex scalar field that starts its evolution at field values $\phi_i$ much larger than its vacuum expectation value $f_a$, rather than at the maximum or at the minimum of the potential, as usually assumed. This can occur in the axion pre-inflationary scenario, e.g.\ through inflationary fluctuations or a non-minimal coupling to gravity. The evolution is nontrivial: parametric resonance fragments the field completely, transferring energy from the radial mode to the angular direction (the axion); cosmic strings form in bursts and decay; and a relic abundance of axions and radial modes is produced (see the sketch in Fig.~\ref{fig:sketch}).
Treating the nonlinear dynamics reliably requires simulating the full complex field, which we did in three dimensions, studying systematically the dependence on $\phi_i/f_a$, up to $\simeq500$. (This is the only free parameter apart from the amplitude of the initial fluctuations.)
Our conclusion is that cosmic strings form from parametric resonance, but they are generically \emph{transient}. Long strings can still appear if  super-horizon fluctuations larger than $f_a$ of the radial mode are generated~\cite{Lyth:1992tw,Gorghetto:2023vqu}, but this is independent of parametric resonance.

We summarize our findings below.
\vspace{-2mm}
\begin{itemize}\setlength{\itemsep}{3pt}
\setlength{\parskip}{0pt}
\setlength{\parsep}{0pt}
\item After fragmentation, string loops are produced in bursts every time the average field crosses the origin, through a mechanism analogous to Schwinger pair production. Periodic string formation of this kind was found in Ref.~\cite{Fedderke:2025sic} for a rotating field.

\item The strings produced by parametric resonance are not stable.
When the oscillations end, the field settles on one side of the vacuum manifold,
selected by $\phi_i$, so the phase is not uniformly distributed and the
network is biased. The bias grows with time and the network decays
without approaching a scaling regime. Our results
therefore do not support the picture that parametric resonance leads to a non-thermal symmetry restoration followed by the formation of a stable, long-lived
network (see e.g.~\cite{Kawasaki:2013iha}).
 The duration of the era when cosmic strings are around grows logarithmically with $\phi_i/f_a$, see Eq.\,(\ref{eq:DeltaN})  and Fig.~\ref{fig:Tdec}.

\item Only for a small fraction of initial displacements, at the transitions
between $\phi_f=\pm f_a$, the network is weakly biased and long-lived. Away from these, for $\phi_i/f_a=\mathcal{O}(100)$, the strings decay at $a_{\rm dec}\sim a_{\rm min}$, the time at which the homogeneous field would reach the minimum. The ratio $a_{\rm dec}/a_{\rm min}$ decreases mildly as the displacement grows, suggesting an even earlier decay, possibly because the fluctuations backreact on the zero mode for longer. Extrapolating the measured trend to much larger displacements, the strings decay well before nucleosynthesis in the whole parameter space of
Fig.~\ref{fig:Tdec}.

\item We computed the spectrum and the abundance of the axions produced from parametric resonance after the field has settled to the minimum. The
spectrum has a three-peak structure related to the transfer of energy from the IR to the UV via the nonlinear interactions, and the number density is $\kappa\simeq0.6$--$0.7$ times the naive estimate
$\sqrt{\lambda}\phi_i^3(a_i/a)^3$ in the range we could test,
$20\lesssim\phi_i/f_a\lesssim50$, with a preference for a decrease of $\kappa$ with $\phi_i/f_a$ at large $\phi_i/f_a$.

\end{itemize}

Our conclusions come however with a few limitations: The decay time of the network and the axion abundance have been calculated for $\phi_i/f_a\lesssim 500$ and $\lesssim50$, respectively. Beyond simple power-law fits, we did not attempt to reconstruct these quantities to the much larger displacements that could be relevant for some phenomenological scenarios, e.g. for the QCD axion. In addition, we did not follow the weakly biased networks until their decay, and we limited our study fragmentation during radiation domination. Finally, we fixed the amplitude of the initial fluctuations to $\sigma^2=0.1\,f_a^2$. We checked that varying it shifts the fragmentation time only logarithmically, as expected from Eq. \eqref{eq:afrag}, and does not change our conclusions.

Our results have several applications. First, the abundance results obtained in Sec.~\ref{sec:numberdensity} have direct implications on axion dark matter from parametric resonance, which we study in Ref.~\cite{GNS2026DM}, extending the analysis of Refs.~\cite{Co:2017mop,Co:2020dya}. Specifically, for a small enough quartic coupling $\lambda$ and a large enough inflationary scale $H_{\rm inf}$, axion production can be dominated by parametric resonance. In that case the bound on dark matter isocurvature fluctuations at CMB scales translates into a bound on $\lambda$ instead of one on the inflationary scale.  Moreover, a large gravitational-wave background, peaked at high frequencies, is produced, as shown in Ref.~\cite{GNS2026GW}. The same dynamics applied to a real scalar field generate a biased network of domain walls, which avoids the domain-wall problem without a term in the potential that explicitly breaks the $\mathbb{Z}_2$ symmetry; we study this in Ref.~\cite{GNS2026DW}.

Our work is also relevant to the isocurvature problem of axion dark matter
from the standard misalignment mechanism. It is known that a large displacement of the radial mode during inflation acts as a larger effective decay constant, which suppresses the axion fluctuations~\cite{Linde:1991km,Graham:2025iwx,Lyu:2026rwo}. In
Ref.~\cite{Graham:2025iwx} the parameter space is restricted by requiring
that the field never fragments. Since the strings produced after
fragmentation are transient, our results suggest that this requirement may be
relaxed, away from the discrete displacements that give long-lived networks. Parametric resonance of the PQ field also occurs after PQ inflation~\cite{DalCin:2023uai}, and our results suggest that, there too, it does not generically produce a long-lived network of cosmic strings. More generally, our results apply to preheating whenever the inflaton is a complex scalar with a spontaneously broken $U(1)$ symmetry.

Finally, if $\phi_i/f_a\gtrsim20$, parametric resonance occurs for any value of $\lambda$, which only
sets the scale of the amplified modes and the time at which the oscillations
start. Observable effects, however, require a small quartic coupling, both
for $\phi_i$ to reach large values and for the axions to make up the dark
matter~\cite{GNS2026DM}. It will thus be important to scrutinize models that
motivate a small quartic coupling of the PQ field, such as flat directions in
softly broken supersymmetry, or a radial mode that is itself a
pseudo-Nambu--Goldstone boson.

\vspace{.2cm}
\section*{Acknowledgments}We thank Ed Hardy, Javier Rubio and Stefan Stelzl for discussions. This research was supported in part through the Maxwell computational resources
operated at Deutsches Elektronen-Synchrotron DESY, Hamburg,
Germany. This work is supported
by the Deutsche Forschungsgemeinschaft under Germany’s
Excellence Strategy—EXC 2121 “Quantum Universe”—
390833306. The work of MG was supported by the Alexander von Humboldt foundation and by the Italian Ministero dell’Università e
della Ricerca through the FIS 3 project FIS-2024-04287 (DD n. 18010 12-11-2025, CUP B53C25004240001). We thank Mariachiara Ingicco for discussions in the preliminary stages of this work.

\newpage

\appendix
\section{More analytical details}\label{app:Mathieu}
In this appendix we show the presence of domains with a size $\ell_\mathrm{dom}\sim k_\star^{-1}$. As introduced in the main text, the Mathieu equation has the form
\begin{equation}
    \frac{d^2y}{dz^2}+[A+2q\cos(2z)]y=0,
    \label{eq: Mathieu}
\end{equation}
and the general solution is provided by the Floquet theorem
\begin{equation}
    y=P(z)e^{\bar\mu z}
    \label{eq:sol Mathieu}
\end{equation}
where $P(z)$ is a periodic function and $\bar\mu$ is the Floquet exponent. We can estimate this quantity solving the Mathieu equation in perturbation theory for $q\ll1$ and $A\approx1$. At zero order in $q$, the equation matches a harmonic oscillator with the simple solution $y(z)=B_0\cos(z)+C_0\sin(z)$. This motivates the ansatz
\begin{equation}
    y(z)=B(z)\cos(z)+C(z)\sin(z)
    \label{eq:Mathieu ansatz}
\end{equation}
valid if $q$ is small. The functions $B, C$ are constant in the limit $q=0$. Therefore we expect they are slowly varying for $0<q\ll1$. In particular, they follow the hierarchy $B^{(n)}\approx q^n B_0$, where $(n)$ is the $n$-th derivative in $z$. Plugging the ansatz in Eq.\,\eqref{eq:Mathieu ansatz} in the Mathieu equation, we get
\begin{equation}
    \cos(z)[2C_0\bar\mu+(A-1+q)B_0]+\sin(z)[-2B_0\bar\mu+(A-1-q)C_0]+qB_0\cos(3z)+qC_0\sin(3z)=0
\end{equation}
where we assumed $B=B_0e^{\bar\mu z},C=C_0e^{\bar\mu z}$ and neglected second derivatives, $B'',C''$, compatible with a linear expansion in $q$. Projecting onto the basis $\int\cos(z)dz$,$\int\sin(z)dz$ we get two equations for $B_0,C_0$
\begin{align}
    2\bar{\mu} C_0+(A+q-1)B_0&=0\,,\\
    2\bar{\mu} B_0-(A-q-1)C_0&=0\,.
\end{align}
Imposing the determinant to be zero we get an approximate expression for the Floquet exponent
\begin{equation}
    \bar\mu=\frac{1}{2}\sqrt{q^2-(A-1)^2}\,.
\end{equation}
In addition, from the first relation we find that $C_0/B_0=-(A-1+q)/(2\bar\mu)$, so the periodic function is given by
\begin{equation}P(z)=B_0\left(\cos z-\frac{A-1+q}{2\bar\mu}\sin z\right) \simeq \sqrt{2}B_0\cos(z+\pi/4) \,,
    \label{eq: P(z)}
\end{equation}
where $B_0$ has to be set from the initial conditions. The approximation in the last step is valid in the regime $A\simeq 1$ and $\bar{\mu}\simeq |q|/2$.

\vspace{2mm}\noindent
{\bf Domain solution.}\nopagebreak

\vspace{-1mm}
\noindent

\begin{figure}
    \centering
    \includegraphics[width=0.5\linewidth]{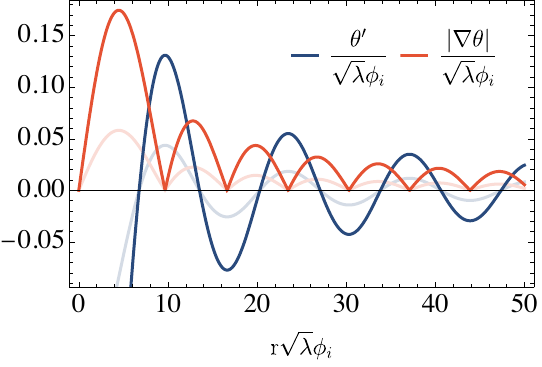}
    \caption{{\small The profile of the axion field velocity in conformal time (blue) and its gradient (red), obtained from the analytic approximation of $\delta\mathcal{X}$ in Eq.\,\eqref{eq: analytical imaginary part}. These quantities are computed after two (faded curves) and three oscillations of $\phi$, $z=(4\pi,6\pi)$.}}
    \label{fig:AnDomains}
\end{figure}

We show now that an approximate solution exhibiting the same features that we observe on the lattice for $\theta'(\tau,\vec{x})$ and $|\nabla\theta|(\tau,\vec{x})$ can be found analytically.  The axion field is
\begin{equation}
    \theta=\arctan\left(\frac{\delta\mathcal{X}}{\varphi_0}\right),
    \label{eq:axion angle def}
\end{equation}
where $\delta\mathcal{X}$ can be obtained as the anti-Fourier transform of  $\mathcal{X}_k$. Using the solution of the Mathieu equation, Eq.\,\eqref{eq:sol Mathieu}, we can write
\begin{equation}
    \delta\mathcal{X}(z,\vec{x})=\int\frac{d^3 k}{(2\pi)^3}P_{\vec{k}}(z)e^{\bar\mu_k z}e^{i\vec{k}\vec{x}}\,.
\end{equation}
Approximating the band as a delta function, we can replace $\exp({\bar\mu_k z})\approx\Delta \bar{k}_\star\delta(\bar{k}-\bar{k}_\star)\exp{(\bar\mu_{k_\star} z)}$, with a dimensionless $\bar{k}=k/(\sqrt{\lambda}\phi_i)$. Therefore, moving to spherical coordinates the integral simplifies to
\begin{equation}
    \delta\mathcal{X}(z,\vec{x})=\frac{\sqrt{2}\bar{k}_\star^2\Delta \bar{k}_\star}{(2\pi)^3}e^{\bar{\mu}_{k_\star} z}\cos(z+\pi/4)\int d\Omega B_0(k_\star,\hat k)e^{ik_\star \hat k\cdot\vec{x}},
\end{equation}
where we set $P_{k_\star}=\sqrt{2}B_0(k_\star,\hat k)\cos(z+\pi/4)$ from Eq.\,\eqref{eq: P(z)} where $B_0(k_\star,\hat k)$ is a general initial conditions. The integral can be solved expanding the argument in spherical harmonics giving the final solution
\begin{equation}
    \delta\mathcal{X}(z,\vec{x})=\frac{\bar{k}_\star^2\Delta \bar{k}_\star}{\sqrt{2}\pi^2}e^{\bar\mu_{k_\star} z}\cos(z+\pi/4)\sum_{\ell,m}i^\ell c_{\ell m}Y_{\ell m}(\hat{x})j_\ell(k_\star \mathrm{r}),
\end{equation}
where $Y_{\ell m}$ are spherical harmonics, $j_\ell$ are Bessel functions and the coefficients $c_{\ell m}$ set the initial conditions. This expression contains a single, time-independent spatial frequency $k_\star$, which suggests structures of size $\sim k_\star^{-1}$. In particular, we expect two-dimensional surfaces on which $\delta\mathcal{X}=0$, with radial spacing $\Delta\mathrm{r}\sim\pi/k_\star$. To study the solution more easily, we impose spherical symmetry on the initial conditions, so that the expression reduces to
\begin{equation}
    \delta\mathcal{X}(z,\mathrm{r})=\frac{\bar{k}_\star\Delta \bar{k}_\star}{\sqrt{2}\pi^2}e^{\bar\mu_{k_\star} z}\cos(z+\pi/4)\frac{\sin(k_\star\mathrm{r})}{\mathrm{r}} \, .
    \label{eq: analytical imaginary part}
\end{equation}
This solution has the separable form $\delta\mathcal{X}=T(z)S(\mathrm{r})$, where $S(\mathrm{r})$ has time-independent zeros at $\mathrm{r}_n=n\pi/k_\star$. This makes the domains of opposite axion velocity manifest. From the definition in Eq.\,\eqref{eq:axion angle def}, the time derivative of the axion perturbation is
\begin{equation}
    \partial_z\delta\theta\approx\frac{S(\mathrm{r})}{\cos(z)^2}(T'(z)\cos(z)+T(z)\sin(z))\,.
\end{equation}
The axion velocity therefore has the same zeros as $S(\mathrm{r})$. Moreover, the time-dependent factor is negative at all times, so the velocity has a fixed sign within each domain of size $\Delta\mathrm{r}=\pi/k_\star$ and vanishes on its boundaries. For the gradient we find
\begin{equation}
    |\nabla\delta\theta|=\frac{1}{\mathrm{r}^2\cos(z)}\left|T(z)\left(k_\star\mathrm{r}\cos(k_\star\mathrm{r})-\sin(k_\star \mathrm{r})\right)\right|\,,
\end{equation}
which, for $n\gg1$, is maximal at $\mathrm{r}=n\pi/k_\star$. This agrees with the lattice simulations, where the gradient energy is concentrated on the domain boundaries. Fig.\,\ref{fig:AnDomains} shows the spatial profiles of the axion velocity and of its gradient: the zeros are equally spaced, the velocity changes sign across them, and the gradient is maximal there.

\vspace{2mm}\noindent
{\bf Domain evolution in non linear regime.}\nopagebreak

\begin{figure}
    \centering
    \includegraphics[width=0.6\linewidth]{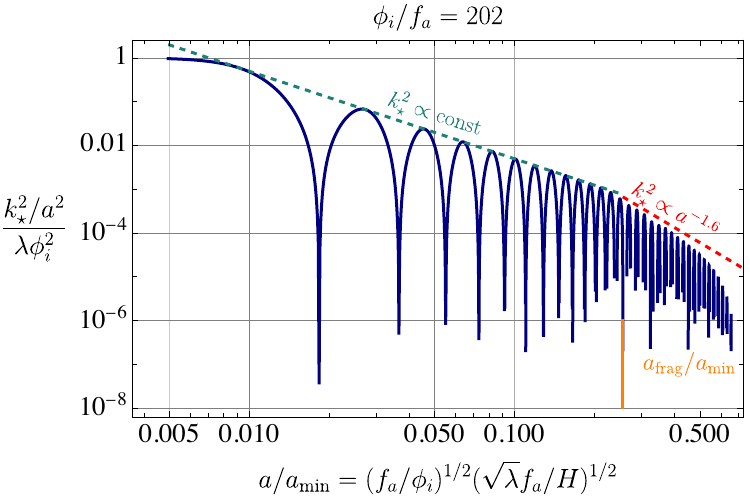}
    \caption{{\small Right-hand side of Eq.\,\eqref{eq: resonant condition}, computed from a lattice simulation with $\phi_i=202f_a$ (blue). Its envelope follows the scaling expected for a constant comoving resonant momentum $k_\star$ in the linear regime (dashed green), and decreases faster after fragmentation, as $k_\star^2\propto a^{-1.6}$ (dashed red).}}
    \label{fig: resonant momentum}
\end{figure}

\vspace{-1mm}
\noindent
Once $\delta\mathcal{X}\sim\varphi_0$, higher-order terms become relevant and the perturbative treatment breaks down. The first effect we expect is a damping of the oscillations of $\phi_0$, due to the backreaction of the perturbations on the zero mode. This already suggests a shift of the resonant momentum $k_\star$ towards the IR, which the nonlinear terms make even faster. To see this explicitly, we write the full equation of motion for $\mathcal{X}_k$:
\begin{align}
    \mathcal{X}_k''&+[k^2+\lambda\phi_i^2\varphi_0^2-\lambda a^2f_a^2]\mathcal{X}_k\\
    &+2\lambda\phi_i^2\varphi_0\int\frac{d^3p}{(2\pi)^3} \varphi_{k-p}\mathcal{X}_p+\lambda\phi_i^2\int\frac{d^3pd^3q}{(2\pi)^6}\varphi_p\varphi_q\mathcal{X}_{k-p-q}+\lambda\phi_i^2\int\frac{d^3pd^3q}{(2\pi)^6}\mathcal{X}_p\mathcal{X}_q\mathcal{X}_{k-p-q}=0,
    \label{eq:non-linear Mathieu}
\end{align}
where the three scattering terms in the second line are now relevant. Assuming that the fluctuations are still approximately Gaussian right after fragmentation, we can simplify Eq.\,\eqref{eq:non-linear Mathieu} with the Hartree approximation~\cite{Kofman:1996xs,Berges:2004yj}, obtaining
\begin{equation}
    \mathcal{X}_k''+[k^2+\lambda\phi_i^2\varphi_0^2-\lambda a^2 f_a^2+\lambda\phi_i^2\langle\delta\varphi^2\rangle+3\lambda\phi_i^2\langle\delta\mathcal{X}^2\rangle]\mathcal{X}_k\approx0
    \label{eq:Hartree_equation}
\end{equation}
where we replaced the convolutions by spatial averages, using $\langle\varphi_{\vec p}\,\varphi_{\vec q}\rangle=(2\pi)^3\delta^{(3)}(\vec p+\vec q)\,\mathcal{P}_\varphi(p)$ and $\int\!\frac{d^3p}{(2\pi)^3}\,\mathcal{P}_\varphi(p)=\langle\delta\varphi^2\rangle$, and similarly for $\delta\mathcal{X}$.\footnote{The term linear in $\mathcal{X}$, $\varphi_{k-p}\mathcal{X}_p$, is proportional to $\langle\delta\varphi\,\delta\mathcal{X}\rangle$, which vanishes by the symmetry $\mathcal{X}\to-\mathcal{X}$.} The effective mass terms shift the resonance band to lower momenta. Indeed, Eq.\,\eqref{eq:Hartree_equation} is a Mathieu-like equation of the form $\mathcal{X}_k''+[A_k+\lambda\phi_i^2\varphi_0^2(\tau)]\mathcal{X}_k\approx0$, with $A_k\approx k^2+\lambda\phi_i^2\big(\langle\delta\varphi^2\rangle+3\langle\delta\mathcal{X}^2\rangle\big)$. The resonance condition, $A_k/(\lambda\phi_i^2)\approx1$, then translates into
\begin{equation}
    \frac{k_\star^2}{a^2}\approx\lambda\phi_0^2-\lambda\langle\delta\phi^2\rangle-3\lambda\langle\delta\chi^2\rangle.
    \label{eq: resonant condition}
\end{equation}
During the linear regime the variances are negligible and $k_\star/a\approx\sqrt{\lambda}\phi_0\propto a^{-1}$, so the resonant momentum is constant in comoving coordinates. Once the field is fragmented, the backreaction on the zero mode and the nonzero variances shift $k_\star$ towards the IR. Fig.\,\ref{fig: resonant momentum} shows the right-hand side of Eq.\,\eqref{eq: resonant condition} from a lattice simulation with $\phi_i=202f_a$. After fragmentation its envelope decreases as $a^{-3.6}$, faster than the $a^{-2}$ of the linear regime. By Eq.\,\eqref{eq: resonant condition}, the comoving resonant momentum then decreases as $k_\star^2\propto a^{-1.6}$, i.e.\ $k_\star\propto a^{-0.8}$. As anticipated in Sec.\,\ref{sec:numberdensity}, this is consistent with the shift of the peak of the axion energy spectrum in the central panel of Fig.\,\ref{fig:axion-energy-density-evolution}.

\vspace{2mm}\noindent
{\bf Evolution of the number of strings.}

\begin{figure}
    \centering
    \includegraphics[width=0.7\linewidth]{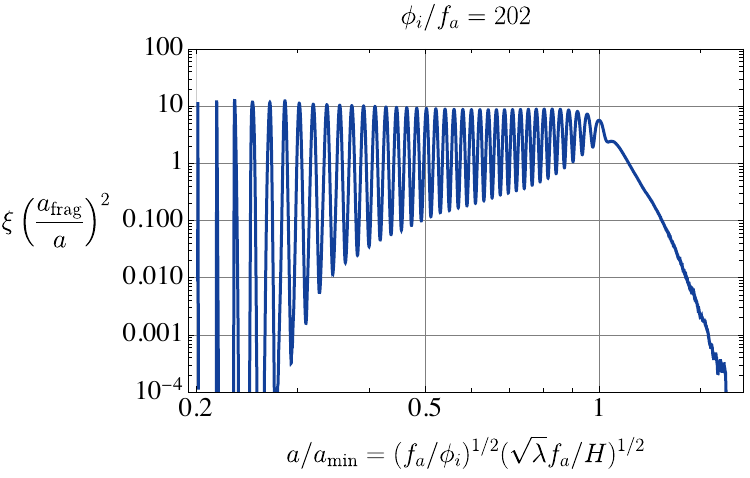}
    \caption{{\small Number of strings per Hubble patch, divided by $(a/a_{\rm frag})^2$. The bursts start at $a\simeq a_{\rm frag}$ with $\xi\simeq10$, and their heights then grow roughly as $a^2$. Deviations from this scaling arise from changes in the size of the loops and of the surfaces, and from a more efficient production of loops as more energy is transferred to field gradients. Around $a_{\rm min}$ the domains start to disappear, which reduces the number of loops nucleated at each burst.}}
    \label{fig: xi_scaling}
\end{figure}

\vspace{-1mm}
\noindent
As mentioned in Sec.~\ref{sec:nonlinear}, the strings appear as small loops on the surfaces, with a size of order the inverse resonant momentum of the linear regime, $\pi/k_\star$. We assume that this scale remains fixed in comoving coordinates also after fragmentation, so that the physical size of the loops grows as $\ell_{\rm loop}\propto a$, and that the number of loops nucleated at each burst in a comoving volume, $N_{\rm loop}$, is constant, since the total area of the surfaces is approximately fixed. The total string length in a region of physical size $L\propto a$ is then $\ell_{\rm tot}=N_{\rm loop}\ell_{\rm loop}\propto a$ and, since $t\propto a^2$ in radiation domination, the number of strings per Hubble patch at the bursts scales as
\begin{equation}
\xi=\frac{\ell_{\rm tot},t^2}{L^3}\propto a^2 .
\end{equation}
Fig.\,\ref{fig: xi_scaling} shows $\xi/a^2$ after fragmentation: the estimate above describes the heights of the bursts reasonably well. The scaling fails around $a_{\rm min}$, as expected, since the domains are then no longer well defined and fewer loops are produced.

This scaling is informative about the surfaces themselves. As shown above, after fragmentation the peak of the axion spectrum drifts towards the IR, $k_\star\propto a^{-0.8}$. If the surfaces followed this drift, the comoving size of the loops would grow as $a^{0.8}$ and their number per comoving volume would decrease as $a^{-2.4}$, giving $\ell_{\rm tot}\propto a^{-0.6}$ and hence $\xi\propto a^{0.4}$, much slower than observed. The agreement with $\xi\propto a^2$ therefore indicates that the size of the nucleated loops stays close to the comoving scale imprinted at fragmentation, even though the peak of the spectrum moves to lower momenta.

\printbibliography

\end{document}